\documentclass{ieeeaccess}
\usepackage{cite}
\usepackage{amsmath,amssymb,amsfonts}
\usepackage{algorithm}
\usepackage{algpseudocode}
\usepackage{graphicx}
\usepackage{textcomp}
\usepackage{booktabs}
\usepackage{array}
\usepackage{bm}
\makeatletter
\AtBeginDocument{\DeclareMathVersion{bold}
\SetSymbolFont{operators}{bold}{T1}{times}{b}{n}
\SetSymbolFont{NewLetters}{bold}{T1}{times}{b}{it}
\SetMathAlphabet{\mathrm}{bold}{T1}{times}{b}{n}
\SetMathAlphabet{\mathit}{bold}{T1}{times}{b}{it}
\SetMathAlphabet{\mathbf}{bold}{T1}{times}{b}{n}
\SetMathAlphabet{\mathtt}{bold}{OT1}{pcr}{b}{n}
\SetSymbolFont{symbols}{bold}{OMS}{cmsy}{b}{n}
\renewcommand\boldmath{\@nomath\boldmath\mathversion{bold}}}
\makeatother

\newcommand{\todo}[1]{\textcolor[rgb]{0.8,0,0}{[#1]}}
\newcommand{\figfile}[3]{\IfFileExists{figs/#1}{\includegraphics[width=#2]{figs/#1}}%
  {\fbox{\parbox[c][0.18\textheight][c]{\dimexpr#2-2\fboxsep-2\fboxrule\relax}{\centering\small\todo{\detokenize{#1}: #3}}}}}

\begin{document}
\history{Preprint --- December 2026. This manuscript has not yet been peer-reviewed.}

\title{Liquid-Metal Frequency-Agile Arrays for Interference Nulling in Upper Mid-Band (FR3) Small Cells}

\author{\uppercase{Spyros Lavdas}\authorrefmark{1,2},
\uppercase{George A. Ropokis}\authorrefmark{1,2},
\uppercase{and Constantinos B. Papadias}\authorrefmark{1,2}}
\address[1]{Department of Computing and Mathematics, Deree -- The American College of Greece, Athens, Greece (e-mail: slavdas@acg.edu)}
\address[2]{SWiFT Lab, The American College of Greece, Research Center, Athens 15342, Greece}
\tfootnote{The MULTIPLY-6G project has received funding from the Smart Networks and Services Joint Undertaking (SNS JU) under the European Union's Horizon Europe research and innovation programme under Grant Agreement No 101293106. Views and opinions expressed are however those of the author(s) only and do not necessarily reflect those of the European Union or the SNS JU. Neither the European Union nor the granting authority can be held responsible for them.}

\markboth
{Lavdas \headeretal: Liquid-Metal Frequency-Agile Arrays for Interference Nulling in FR3 Small Cells}
{Lavdas \headeretal: Liquid-Metal Frequency-Agile Arrays for Interference Nulling in FR3 Small Cells}

\corresp{Corresponding author: Spyros Lavdas (e-mail: slavdas@acg.edu).}

\begin{abstract}
Small cells in the upper mid-band share a few channels, and their weakest users
are limited by interference from neighbouring access points. Placing nulls
normally needs a phase shifter behind every element. We study a different
approach: a four-by-four liquid-metal array whose elements are tuned by filling
short gaps with liquid metal, so that one control selects the channel and, by
detuning some elements, also places a null. The array is designed and simulated
in full wave, so its fields include mutual coupling, losses and mismatch. These
fields drive a system-level simulation of hotspot small cells based on the models
of the Third Generation Partnership Project. To the best of our knowledge, this is
the first time a liquid-metal array is studied in such a simulation with
full-wave fields. Without phase shifters, switches or bias networks, the
liquid-metal nulls raise the signal-to-interference-plus-noise ratio of the
weakest five percent of users by 2.8 and 2.4~dB with four and two channels, as
much as a five-bit phase-shifter array, and not through lower transmit power.
With angular spread, a null designed on the statistics of the spread keeps about
eighty percent of this gain. A dynamic study with file traffic shows that a plan
set once and held serves the weakest users almost as well as ideal instant
tracking; tracking helps only if switching takes less than about 0.1~s. For the
deployment and traffic studied, slow reconfiguration is therefore sufficient, and
liquid metal provides it with no power to hold its state.
\end{abstract}


\titlepgskip=-21pt

\maketitle

\section{Introduction}
\label{sec:introduction}

\PARstart{T}{he} upper mid-band (FR3, about 7 to 24~GHz) has much more spectrum than
the crowded bands below 7~GHz, and its signals travel better than millimetre-wave
signals \cite{kang2024uppermid}. Because the band is so wide, cellular systems in
FR3 will likely need to be agile and use both space and frequency in a smart way
\cite{kang2024uppermid}. A natural first use is small cells in hotspots
\cite{3gpp36842}. Here the access points (APs) are only tens of metres apart and
share a few channels. A user at the edge of a hotspot then hears the APs of the
next hotspot on the same channel. These users are the weakest in the network, and
they are the ones we want to help.

The network has two tools against this interference. It can give each AP a good
channel, which is a classic graph problem in wireless networks
\cite{dai2025graphsurvey}. And it can shape the beam of each AP, so that it puts
a null towards the foreign user it disturbs most. Shaping the beam normally needs
a phase shifter behind every element \cite{gharsalli2026phaseshifter}, or
elements switched or tuned with PIN diodes, varactors or RF-MEMS. These parts
need a bias voltage, are non-linear, or need high control voltages and switch
slowly \cite{ramahatla2022review}. MEMS devices often need a voltage all the time
just to stay in their state \cite{gough2014electrowetting}.

Liquid-metal (LM) antennas work in a different way. They change their shape by
moving a conductive fluid, with micro-pumps or with electrochemical control
\cite{paracha2020lm}, and the metal stays in place when the control signal is
removed \cite{gough2014electrowetting}. So an LM antenna holds its state with no
power. The cost is speed: the liquid needs hundreds of milliseconds to move
\cite[Fig.~2]{gough2014electrowetting}. Fluid and liquid antennas are also an
active topic in communications, where the antenna adapts to the channel and helps
against interference \cite{wong2021fas, hong2026fassurvey}. In our earlier work
we showed EGaIn antennas with beam steering and frequency tuning by microfluidic
control \cite{lavdas2025egain}. A frequency-agile LM array can serve both tools of
the network with the same hardware. When all elements are in the same state, the
state picks the channel. When some elements are detuned, the pattern changes and
a null appears.

This raises a simple question: is slow switching enough for the network? If the
network must follow the load and change channels and nulls all the time, a
switching time of a fraction of a second may cost more than the nulls give. If a
plan set once is enough, then the slow liquid that holds its state for free is
exactly what the network needs. LM antennas with tunable frequency, gain or beam
have been designed and measured as single elements and small arrays
\cite{dey2016microfluidic, morishita2013lm, ji2025lowrcs}. At system level,
small-cell APs with pattern-reconfigurable PIN-diode antennas have shown gains in
capacity and coverage \cite{hossain2017parasitic}, and frequency-reconfigurable
metasurface antennas have been studied for a single link \cite{deshpande2025icc}
and for ad hoc networks \cite{deshpande2025milcom}. In these studies the antenna is
usually an ideal model. For example, the metasurface antenna in
\cite{deshpande2025icc} is described by an ideal Lorentzian element, and mutual
coupling is left for future work. A real array is different: its elements couple,
the metal and the substrate have losses, and its nulls are not as deep as an ideal
model predicts. But, to our knowledge, no work
has tested a frequency-agile LM array inside a multi-cell 3GPP system-level
simulation with full-wave patterns, and no work has asked how fast such an array
must switch.

In this paper we place a $4\times4$ LM frequency-agile array in the hotspots of
TR~36.842 \cite{3gpp36842}, with the urban-micro channel of TR~38.901
\cite{3gpp38901}. The contributions of this paper are:
\begin{enumerate}
\item \emph{A real liquid-metal array, not an ideal antenna, in a 3GPP
system-level simulation.} We do not assume an ideal pattern for the AP. We design
a real $4\times4$ liquid-metal array and compute its fields in CST for all eight
states on all eight channels, with all 16 ports excited together. These fields
include the mutual coupling between the elements, the losses of the metal and the
substrate, the mismatch, and the edges of the finite array, and they go directly
into the simulation. When the elements are in different states, a simple model
gives the pattern; we check it against CST, also on 24 states chosen by the
network, and we limit the depth of its nulls to what CST shows, so the network
never sees a null deeper than the real array can make. To our knowledge, this is the first time a liquid-metal array is taken from
a full-wave design to a 3GPP system-level result (Section~III).
\item \emph{Detuning as a way to make nulls.} The array has no phase shifters, no
RF switches and no bias network. Its only control is the state of the liquid in
each element. An element tuned to another channel still radiates, but with a
different phase and a lower amplitude. We use this as a small codebook to place
nulls, so the same liquid that picks the channel also shapes the beam. We compare
it with a 5-bit phase-shifter array that follows the same rule (Section~V).
\item \emph{The nulls help the weakest users.} With 4 and 2 channels the LM nulls
raise the 5\,\% SINR by 2.8 and 2.4~dB, and still by 2.2 and 1.9~dB if the nulls
are made shallower. This gain comes from the direction of the null and not from
lower power. Even with only eight states and no phase shifters, the LM array does
as well as the 5-bit phase-shifter array, and slightly better with 8 and 4
channels, also when both use a much larger search (Section~VI).
\item \emph{Angular spread.} In a real channel the signal leaves the AP over a
range of angles, and a narrow null gets filled. A null designed on the statistics
of the spread brings back about 80\,\% of the gain, and the LM array comes within
0.3~dB of the phase-shifter array, also with a much larger search. In this case
the model agrees with CST within 0.5~dB. The AP needs only the statistics of the spread, not the
exact channel, so a good null can be designed once and then held, which is what
liquid metal does at no power (Section~VII).
\item \emph{How fast the liquid must move.} A plan that is set once and then held
is almost as good as ideal, instant tracking of the load. With a real switching
time, tracking helps only if switching takes less than about 0.1~s (4 channels),
and at 1~s it costs a lot. So, for the deployment and traffic we study, slow
switching is sufficient, and this is how liquid metal works (Section~VIII).
\end{enumerate}

The rest of the paper is organised as follows. Section~II reviews related work.
Section~III describes the array and Section~IV the system model. Section~V gives
the algorithms. Sections~VI to VIII present the results: static, with angular
spread, and dynamic. Section~IX discusses the results and Section~X concludes the
paper.
\section{Related Work}
\label{sec:related}

Reconfigurable antennas change their frequency, pattern or polarisation, and they
are seen as a key part of future 6G arrays \cite{liu2026raa}. Most of them use
electronic parts. PIN diodes can switch both the frequency and the direction of a
null in a single element \cite{nikolaou2006pin}. Reviews of the field list the
usual parts and their limits: PIN diodes need a DC bias, varactors are non-linear,
and RF-MEMS need high control voltages and switch slowly
\cite{ramahatla2022review}; the same parts are used for pattern and polarisation
control \cite{suryapaga2024review}. To steer a beam or place a null, an array
normally uses a phase shifter behind each element, and phase shifters come in many
topologies and technologies, each with its own loss and limits
\cite{gharsalli2026phaseshifter}. Losses are a real problem. In a measured RF-MEMS
phase shifter for 5G the losses were 5--7~dB larger than in simulation
\cite{iannacci2020rfmems}, and a payoff metric for reconfigurable antennas shows
that the often neglected losses decide whether a reconfiguration is worth it
\cite{ghassemiparvin2020payoffs}.

Liquid-metal antennas reconfigure in another way: they move a conductor. Liquid
metals can be printed, injected or sprayed, and they can be moved by micro-pumps
or by electrochemical control \cite{paracha2020lm}. A micropump moves the metal in
a monopole that tunes over 4:1 in frequency \cite{dey2016microfluidic}; pressure
changes the length of the elements of a Yagi-Uda array, which then tunes its
frequency and steers its beam \cite{morishita2013lm}; and a liquid-metal surface
tunes a Fabry--Perot antenna from 8.7 to 10.6~GHz, close to our band
\cite{ji2025lowrcs}. Continuous electrowetting places the metal with
sub-millimetre accuracy, and the metal keeps its position when the control signal
is removed \cite{gough2014electrowetting}. A mechanical system can also tune a
whole array in frequency while keeping its pattern stable \cite{sadiq2024singlemotor}.
In our earlier work we used EGaIn for beam steering and frequency tuning in small
$1\times3$ arrays \cite{lavdas2025egain}. All these works study the antenna
itself. They do not test it in a network. Fluid antennas are also studied from the
communication side, where the antenna changes its position or shape to follow the
channel and to avoid interference \cite{wong2021fas, hong2026fassurvey}, but there
the antenna is described by a simple model and not by full-wave fields.

A null can also be made without phase shifters. Changing the phase centre of
dual-mode elements moves the nulls of a linear array with no physical movement
\cite{mitha2023null}, and the reactive loads of passive elements can be optimised
to shape the pattern of an array \cite{salmi2025reactive}. Dynamic metasurface
antennas tune each element with a Lorentzian response, in which phase and
amplitude are coupled. They can select the frequency of a beam for a single user
\cite{deshpande2025icc} and serve several users under SINR constraints
\cite{altinoklu2026lorentzian}. Our detuning codebook has the same kind of
coupling between phase and amplitude, but it comes from the full-wave fields of a
real array and not from an ideal element model.

At network level, small-cell APs with pattern-reconfigurable antennas give up to
29\,\% more capacity than omnidirectional antennas \cite{hossain2017parasitic},
and frequency-reconfigurable metasurface antennas reduce interference in ad hoc
networks \cite{deshpande2025milcom}. Channel assignment itself is a classic graph
problem \cite{dai2025graphsurvey}. When it is written as a potential game, simple
updates by each AP always reach a stable plan \cite{monderer1996potential}.

Our work joins these lines. We take a real liquid-metal array, compute its
full-wave fields with coupling and losses, use the same liquid to choose the
channel and to place nulls, and test it inside a 3GPP system-level simulation of
small cells. We also ask a question the hardware works cannot answer alone: how
fast must the liquid move for the network to gain from it. To our knowledge, this
combination has not been done before.
\section{Frequency-Agile Liquid-Metal Array}
\label{sec:array}

\begin{figure}[!t]
\centering
\includegraphics{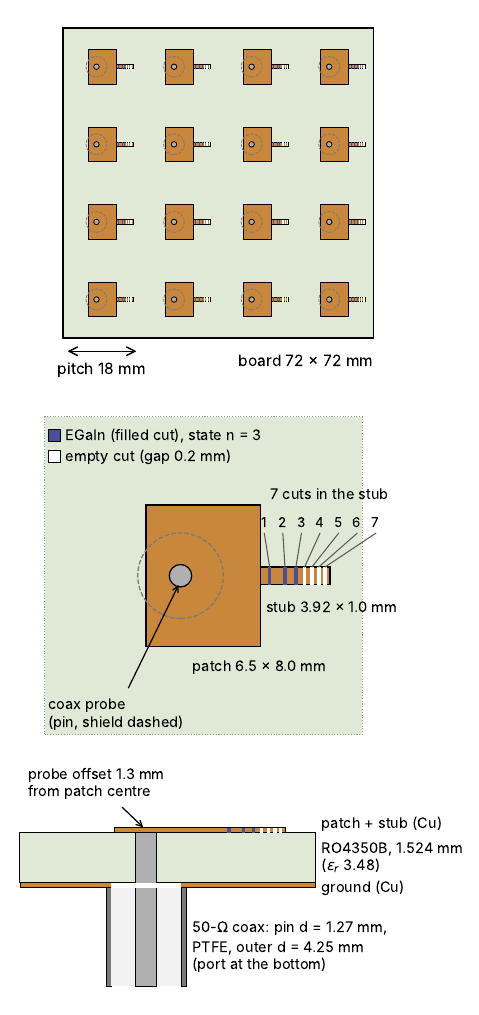}
\caption{The liquid-metal array. Top: $4\times4$ array, all elements in state~3.
Middle: one element; the first $n$ gaps of the stub are filled with EGaIn in
state $n$. Bottom: cut through the coaxial probe (vertical scale $\times2$).}
\label{fig:geometry}
\end{figure}

Each AP uses the $4\times4$ liquid-metal array of Fig.~\ref{fig:geometry}. We
describe it here as real hardware: its geometry, how it is fed, how it is
simulated, and the properties that the network study uses.

\emph{Element.} Each element is a probe-fed patch ($6.5\times8$\,mm) on a
1.524-mm Rogers RO4350B substrate ($\varepsilon_r = 3.48$, $\tan\delta = 0.0037$).
A straight microstrip stub ($3.92\times1$\,mm) leaves one edge of the patch, and
the stub is cut by seven narrow gaps (0.2\,mm). A gap filled with the liquid
metal EGaIn connects the two parts of the stub; an empty gap leaves it open. The
gaps are filled in order from the patch edge, so the state $n\in\{0,\dots,7\}$ of
an element is simply the number of filled gaps. Each filled gap makes the stub
longer and moves the resonance down. The gap positions (0.50 to 3.65\,mm from the
patch edge) were chosen so that the eight states are equally spaced in frequency.
The patch is fed from below by a 50-$\Omega$ coaxial probe (SMA pin, PTFE),
1.3\,mm from the centre of the patch, on the side opposite the stub.

\emph{Array.} Sixteen elements form a $4\times4$ array with a pitch of 18\,mm on a
$72\times72$\,mm board. A passive 16-way splitter feeds all elements with the
same amplitude and phase. The array has no phase shifter, no RF switch and no
bias network. The only control is the liquid in each stub, and once the metal is
in place it stays there with no power.

\emph{Full-wave model.} We simulate the whole array in CST Studio Suite 2019
\cite{cst2019} with the time-domain solver and open boundaries. Each of the 16
elements has its own coaxial port, and all ports are excited together with equal
amplitude and phase, as by the splitter. Copper ($\sigma = 5.8\times10^7$\,S/m)
and EGaIn ($\sigma = 3.4\times10^6$\,S/m) are modelled as lossy metals, and the
substrate with its loss tangent. The results therefore include the mutual
coupling between the elements, the losses of the metals and the substrate, the
mismatch of every port, and the edges of the finite board. The model contains
the copper, the EGaIn and the air in the empty gaps; the cover and the fluid
channels that hold the metal are not part of it.

\begin{figure}[!t]
\centering
\includegraphics{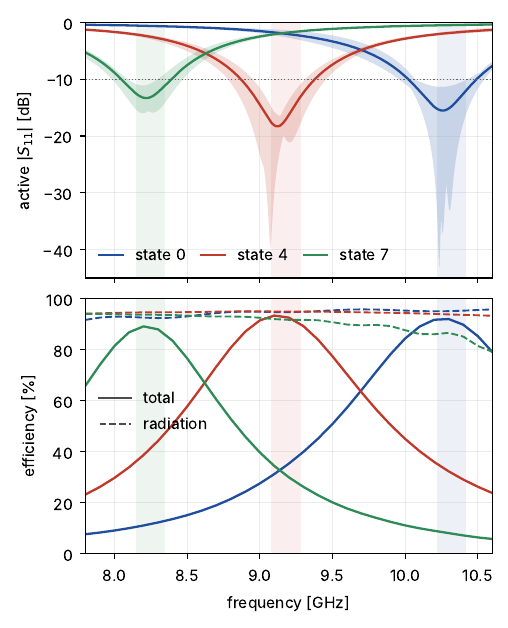}
\caption{Matching of the array (CST), states 0, 4 and 7, all ports excited
together. Top: active reflection, power average over the ports (line) and range
from the best to the worst port (shaded). Bottom: total (solid) and radiation
(dashed) efficiency. Shaded columns: the 200-MHz channel of each state.}
\label{fig:match}
\end{figure}

\emph{Matching and efficiency.} With all elements in state $n$ the array resonates
at $f_n$ = 10.32, 10.05, 9.76, 9.47, 9.18, 8.87, 8.57 and 8.25\,GHz for
$n = 0,\dots,7$. This is a tuning range of 22\,\% in equal steps of
272--318\,MHz. These frequencies, the peaks of the total efficiency, are the
channel centres of Section~\ref{sec:channels}. Fig.~\ref{fig:match} shows the
active reflection of the ports and the efficiency for states 0, 4 and 7. Because
the element is symmetric, ports 9--16 repeat ports 1--8. At the channel centre
every port is below $-10$\,dB. Over the whole 200-MHz channel the worst port
reaches $-9.0$\,dB at one edge of state 7, but the array as a whole reflects at
most 4.8--7.7\,\% of the power. The radiation efficiency is 94--95\,\%, so the
metals and the substrate lose about 5\,\% of the power; the total efficiency on
the own channel is 89--94\,\%.

\emph{Radiation.} On its own channel each state gives a broadside realized gain
of 18.5 (state 0) to 16.5\,dBi (state 7). This is within 0.07\,dB of
$\eta\,4\pi A/\lambda^2$ for the physical aperture, so the array uses its whole
area. The half-power beamwidth grows from $21^\circ$ to $26^\circ$ with the
wavelength, and the side lobes stay 13--15\,dB below the peak. We computed the
realized-gain patterns of all eight states on all eight channels with $1^\circ$
resolution. For all 64 pairs, the integral of the pattern over the sphere agrees
with the total efficiency within 0.085\,dB. Fig.~\ref{fig:library} (left) shows the
boresight gain of every state on every channel, relative to its own channel. A
state tuned two channels away loses 0.6--2\,dB, and one tuned seven channels away
loses 9--11\,dB. Within a 200-MHz channel the boresight gain of every state changes
by at most 0.22\,dB, so we use one pattern per channel. These patterns go directly
into the system-level simulation.

\emph{Detuning codebook.} An element tuned to another channel still radiates, but
with a different amplitude and phase. So on channel $k$ the eight states give
eight complex weights $w(n,k)$, which we extract from the full-wave patterns of
the uniform states. On the channel of state~3 (9.47\,GHz) they span $107^\circ$ in
phase, from $+46^\circ$ for state~0 to $-61^\circ$ for state~7, with amplitudes
from 0 to $-6.4$\,dB (Fig.~\ref{fig:library}, right). Over the eight channels the
phase span is $72^\circ$--$109^\circ$. Phase and amplitude are coupled: a larger
phase shift costs amplitude. This is the only control the array has, and it is
the codebook of the null search in Section~\ref{sec:nulls}.

\emph{Mixed states.} When the elements are in different states, we model the
pattern as
\begin{equation}
 g_{\mathbf S}(\theta,\phi) = G_k\Big(\cos^{q_k}\theta\ \Big|\tfrac{1}{16}\sum_{e=1}^{16} w(S_e,k)\,e^{j\mathbf k\cdot\mathbf r_e}\Big|\Big)^2,
 \label{eq:mixed}
\end{equation}
where $G_k$ is the tuned boresight gain on channel $k$, $q_k$ an element exponent
fitted to the uniform CST pattern, and $\mathbf r_e$ the element positions. The
coupling enters this model only through the weights of the uniform states, so we
checked it against five CST simulations of mixed states on the channel of
state~3. The boresight gain agrees within 0.3\,dB and the pattern within
1.4--2.0\,dB rms above $-30$\,dB. CST places the designed nulls within $3^\circ$ of
the target, but at $-34.5$ to $-40.5$\,dB relative to the boresight, while the
model predicts $-53$ to $-65$\,dB. A real array cannot make nulls as deep as the
model, so we limit the model gain to 35\,dB below the tuned boresight in every
direction (Section~\ref{sec:antenna_model}); Section~\ref{sec:static} also gives
the results with a limit of 25, 30 and 40\,dB.

\begin{figure}[!t]
\centering
\includegraphics{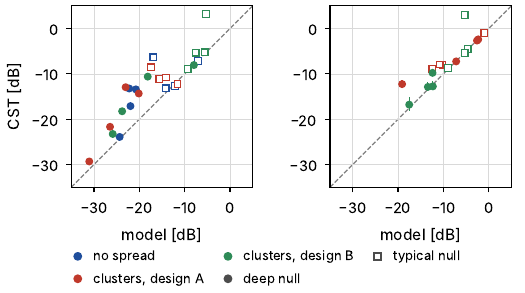}
\caption{Suppression of the victim for the 24 states chosen by the network, CST
against the mixed-state model (dashed: equal values). Left: in the geometric
direction of the victim. Right: through the angular spread of the cluster channel
(16 states); bars: CST at the edges of the channel ($\pm100$\,MHz). Filled: deep
nulls; open: typical nulls.}
\label{fig:cstcheck}
\end{figure}

\begin{figure*}[t]
\centering
\figfile{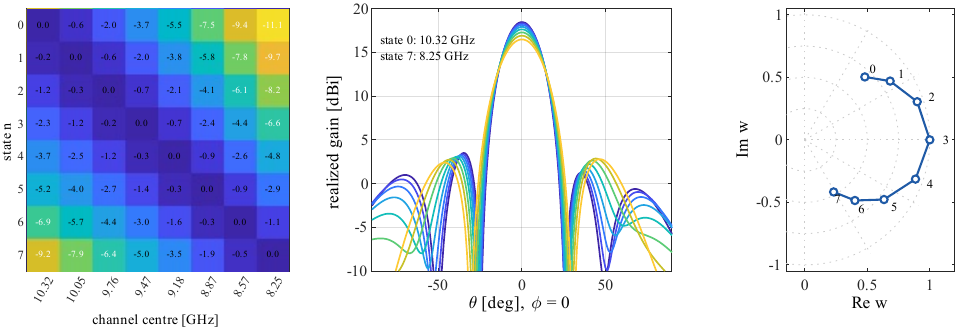}{\textwidth}{boresight gain matrix 8 states $\times$ 8 channels, states on their own channel, codebook on the channel of state 3 -- paper\_fig2.m}
\caption{Frequency-agile LM array (CST). Left: boresight realized gain of every
state on every channel, relative to the gain of the same state on its own channel
[dB]. Center: realized gain of the eight states on their own channels,
$\phi = 0$. Right: detuning codebook on the channel of state~3 (9.47~GHz):
relative complex weight of an element in state $n = 0,\dots,7$.}
\label{fig:library}
\end{figure*}

\emph{Check on the states chosen by the network.} The five cases above were
designed by hand. So we also took 24 mixed states that the null search chose in
the network simulation of Sections~\ref{sec:static} and~\ref{sec:spread}. They
come from three drops and the four channels of the 4-channel plan (10.32, 9.76,
9.18 and 8.57\,GHz), without angular spread and on the cluster channel with
designs A and B of Section~\ref{sec:spread}. In each case we took one deep and one
typical null, at random from the deepest 20\,\% and from the middle 20\,\% of all
nulls, so that the choice does not favour the model. We simulated every state in
CST, with far fields at the channel centre and at $\pm100$\,MHz.
Table~\ref{tab:cstcheck} and Fig.~\ref{fig:cstcheck} compare CST with the model.
The boresight gain agrees within 0.7\,dB, and the worst loss towards the own users
differs by only 0.1\,dB in the median. Through the angular spread of the cluster
channel, which is the case of the main results (Section~\ref{sec:spread}), the
suppression of the victim agrees within 0.5\,dB in the median, and it changes by at
most 1.6\,dB over the channel. In the geometric direction of the victim, however,
CST gives shallower nulls than the model: 3.9\,dB shallower in the median and
5.2\,dB for the deep nulls. The model is therefore optimistic when there is no
angular spread; Section~\ref{sec:static} shows how much this changes the gains. In
one of the 24 states (9.18\,GHz, with many elements far from their resonance) the
null was lost in CST ($+3.2$\,dB instead of $-5.3$\,dB at the victim), while the
boresight gain still agreed. We think that the reason is the coupling between
neighbouring elements in very different states, which the model does not include.

\begin{table}[!t]
\caption{CST Against the Mixed-State Model for 24 States Chosen by the Network (CST $-$ Model).}
\label{tab:cstcheck}
\centering\footnotesize
\setlength\tabcolsep{3pt}
\begin{tabular}{@{}lccc@{}}
\toprule
Quantity [dB] & Median & Range & Within 3\,dB\\
\midrule
Boresight gain & $+0.1$ & $-0.7$ to $+0.4$ & 24/24\\
Worst own-user loss & $-0.1$ & $-1.2$ to $+7.9$ & 23/24\\
Victim suppression, geometric & $+3.9$ & $-0.6$ to $+10.6$ & 11/24\\
\quad deep / typical nulls & $+5.2$ / $+1.7$ & -- & 4/12 / 7/12\\
Victim suppression, clusters & $+0.5$ & $-0.4$ to $+8.3$ & 13/16\\
Edges against centre, clusters$^{*}$ & $0.3$ & $0$ to $1.6$ & 16/16\\
\bottomrule
\multicolumn{4}{@{}p{0.95\columnwidth}@{}}{\scriptsize A positive suppression value means a shallower null in CST. $^{*}$CST only: largest change of the suppression at $\pm100$\,MHz against the channel centre.}
\end{tabular}
\end{table}

\section{System Model}
\label{sec:system}

\subsection{Network Layout}
\label{sec:layout}
We place the small cells as in the hotspot model of TR~36.842 \cite{3gpp36842}
(Table~D-1). The macro layer is a hexagonal grid of 19 sites with three sectors
each and an inter-site distance of 500\,m (TR~38.901, Table~7.2-1
\cite{3gpp38901}). Each sector has four circular hotspots of radius $R = 40$\,m,
and two thirds of the users are dropped uniformly inside the hotspots. We use the
macro layer only for the geometry. It works on a separate carrier, so the small
cells see no macro interference (Table~\ref{tab:params}).

\begin{figure*}[t]
\centering
\figfile{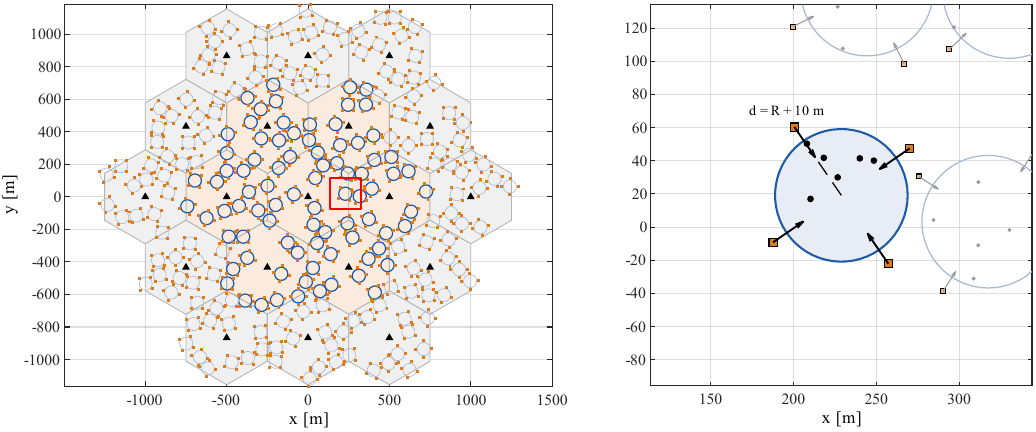}{\textwidth}{whole network and zoom on one hotspot -- paper\_fig1.m}
\caption{Scenario. Left: reference drop, 19 sites, 228 hotspots (blue: the 84
inner hotspots whose users are counted), 912 APs (orange). Right: hotspot~1, the
four own APs at $d = R + 10$~m, aimed at the centre, and the APs of the
neighbouring hotspots.}
\label{fig:scenario}
\end{figure*}

Four access points (APs) serve each hotspot. They sit on a ring of radius
$R + 10 = 50$\,m around the hotspot centre, at a height of 10\,m (the UMi
base-station height of Table~7.2-1), and each one points at the centre. With a
user height of 1.5\,m this gives a mechanical downtilt of
$\arctan(8.5/50) = 9.65^\circ$. Hotspot centres are at least $2R$ apart, and the
ring of every hotspot is turned by a random angle. With 30 users per sector the
network has 228 hotspots, 912 APs and, on average, five users per hotspot
(Fig.~\ref{fig:scenario}). To avoid edge effects, we count only the users of the
84 hotspots of the central seven sites (inner hotspots). The outer hotspots only
create interference.

\subsection{Propagation}
\label{sec:propagation}
All AP--user links follow the UMi--Street Canyon model of TR~38.901 V19.2.0
\cite{3gpp38901}: the path loss, breakpoint distance and effective environment
height of Table~7.4.1-1 and its NOTE~1, the LOS probability of Table~7.4.2-1, and
log-normal shadowing with $\sigma_{SF} = 4$\,dB (LOS) and 7.82\,dB (NLOS). The
LOS state of the links of one AP is spatially correlated, with the correlation
distance of Table~7.6.3.1-2 (50\,m), so users close to each other see an AP in
the same way. We draw the LOS state and the shadowing once per link at the centre
of the band (9.47\,GHz) and keep them for all channels; only the frequency
dependence of the path loss changes from channel to channel. Table~7.4.1-1 is
valid from 10\,m, and the shortest AP--user distance in the reference drop is
11.4\,m. The user equipment (UE) has an isotropic antenna (0\,dBi), and we do not
model polarisation mismatch.

\subsection{Antenna Model}
\label{sec:antenna_model}
Every AP carries the $4\times4$ frequency-agile array of Section~\ref{sec:array}.
For each uniform state $n$ (all 16 elements in state $n$) and each channel $c$, the
realized-gain pattern $g_{n,c}(\theta,\phi)$ comes from the full-wave CST library
(8 states $\times$ 8 channels). We express it in the local frame of the AP and
rotate it by the downtilt. For mixed states, which make the nulls, we use the
model of Section~\ref{sec:array}, which we checked against CST on 29 mixed states,
24 of them chosen by the network. In every direction we limit the model gain to
35\,dB below the tuned boresight gain, the depth that the CST nulls reach; we also
give results with a limit of 25, 30 and 40\,dB.

\subsection{Channel Plan, Power and Interference}
\label{sec:channels}
The eight channels are centred at the total-efficiency peaks of the eight states:
10.32, 10.05, 9.76, 9.47, 9.18, 8.87, 8.57 and 8.25\,GHz (states $n = 0$ to 7).
Each channel is 200\,MHz wide, with 60-kHz subcarriers and 264 resource blocks
(190.08\,MHz occupied), the FR2-1 numerology of TS~38.104 Table~5.3.2-2
\cite{3gpp38104}. There is no RAN4 numerology yet for the upper mid-band, so this
is our assumption. We study three channel sets: all eight channels, four channels
(states 0, 2, 4 and 6) and two channels (states 0 and 4). In the eight-channel set
the worst port of state~7 rises above $-10$\,dB near the upper edge of its channel
(Section~\ref{sec:array}), so there the gain of state~7 is slightly too high. The
four- and two-channel sets, on which our conclusions rest, do not use state~7.

Each active AP transmits $P_t = 30$\,dBm per channel, the pico power of TR~36.842
Table~D-1. We model leakage into the adjacent channels with an adjacent-channel
leakage ratio (ACLR) of 39\,dB at the AP and an adjacent-channel selectivity (ACS)
of 33\,dB at the UE, for the first and the second adjacent channel. The ACLR comes
from the Local Area limits of TS~38.104 (Tables~6.6.3.2-1 and 6.6.3.2-2
\cite{3gpp38104}). It is the weaker of the relative limit (45\,dB) and the absolute
limit ($-32$\,dBm/MHz, which is 39\,dB below the 7-dBm/MHz density of 30\,dBm over
200\,MHz). At 30\,dBm the AP falls in the Medium Range class of TS~38.104
Table~6.2.1-1, whose absolute ACLR limit is looser. So 39\,dB is conservative for
a Local Area AP, and optimistic only for an AP that just meets the Medium Range
limit.

We place the 1st and 2nd adjacent channels at centre offsets of $\pm200$ and
$\pm400$\,MHz, and we weight the leakage between two channels of the plan by the
part of the victim channel that falls inside them. Channels farther apart than the
2nd adjacent channel do not interact. With a plan spacing of 270--320\,MHz,
neighbouring channels of the 8-channel set overlap the 1st adjacent channel, while
the 4- and 2-channel sets overlap at most 20\,\% of the 2nd adjacent channel. The
ACS is the value of TS~38.101-1 Table~7.5-2 for bandwidths up to 100\,MHz
(Table~\ref{tab:params}), applied to 200\,MHz. We give the second adjacent channel
the same value, which is conservative. These FR1 and FR2 radio requirements are
our assumptions for the upper mid-band. The noise power is
$-174 + 10\log_{10}(190.08\cdot10^6) + 9 = -82.2$\,dBm, with the UE noise figure of
9\,dB of TR~38.901 Table~7.8-1.

Each user connects to the AP with the strongest received power, using the uniform
tuned pattern on the first channel of the plan. The user keeps this AP in every
scheme, so all schemes are compared on the same association. An AP with no users is
switched off. User $u$, served by AP $s$ on channel $k$, receives
\begin{align}
 S_u &= P_t\,g_{s,k}(u)/L_{s,u}, \nonumber\\
 I^{co}_u &= \sum_{a\ne s:\,c_a = k} P_t\,g_{a,k}(u)/L_{a,u}, \nonumber\\
 I^{adj}_u &= \sum_{a:\,c_a\ne k}\frac{P_t}{L_{a,u}}\Big[g_{a,c_a}(u)\Big(\tfrac{o^1_{c_a k}}{\mathrm{ACS}_1}+\tfrac{o^2_{c_a k}}{\mathrm{ACS}_2}\Big) \nonumber\\
 &\qquad\qquad + g_{a,k}(u)\Big(\tfrac{o^1_{c_a k}}{\mathrm{ACLR}_1}+\tfrac{o^2_{c_a k}}{\mathrm{ACLR}_2}\Big)\Big],
 \label{eq:sinr}
\end{align}
and $\mathrm{SINR}_u = S_u/(I^{co}_u + I^{adj}_u + N_0)$. Here $L_{a,u}$ is the path
loss with shadowing on channel $k$, $g_{a,c}(u)$ is the gain of AP $a$ in its
current state towards user $u$ at the frequency of channel $c$, and $o^{1,2}_{c k}$
are the overlap fractions defined above. The wanted signal of a foreign AP reaches
the UE with its in-channel gain and is reduced by the selectivity of the UE. Its
leakage into channel $k$ leaves the AP with the gain of its state at the frequency
of channel $k$. In this way the $8\times8$ CST library also gives the out-of-band
rejection of a detuned array.

\subsection{Angular Spread at the AP}
\label{sec:spread_model}
A null is a narrow feature of the pattern. How much it helps in a multipath
channel depends on how the power leaves the AP. We use two models for the
departure side. Both use the per-link large-scale parameters of TR~38.901
Table~7.5-6 (UMi): the azimuth and zenith spreads of departure (ASD, ZSD), the
Ricean factor $K$ for LOS links and, for NLOS links, the zenith offset of
Table~7.5-8. We draw them together with the shadowing, with the cross-correlations
of the table.

\emph{Cluster model (evaluation).} We generate the channel between AP $b$ and user
$u$ with steps 5--8 of TR~38.901 clause~7.5: 12 (LOS) or 19 (NLOS) clusters with
their powers $P_n$, and 20 rays per cluster with their azimuths $\phi_{n,m}$ and
zeniths $\theta_{n,m}$ of departure. We use the UMi cluster parameters of
Table~7.5-6 ($r_\tau = 3$ / 2.1, $c_{ASD} = 3^\circ$ / $10^\circ$, per-cluster
shadowing 3\,dB). If the ray phases are independent, the received power averaged
over the fast fading is
\begin{equation}
 g^{cl}_b(u) = \frac{K}{K+1}\,g_b(\Omega_{0}) + \frac{1}{K+1}\sum_{n=1}^{N}\frac{P_n}{M}\sum_{m=1}^{M} g_b(\theta_{n,m},\phi_{n,m}),
 \label{eq:gcl}
\end{equation}
where $\Omega_0$ is the geometric direction from AP $b$ to user $u$, $M = 20$, and
$K = 0$ for NLOS links. All static results with angular spread
(Section~\ref{sec:spread}) use $g^{cl}$ for every gain in
(\ref{eq:sinr}). The fast fading is thus included in the mean, and the SINR is the
ratio of powers averaged over the fast fading. We draw clusters for all links
shorter than 150\,m (16\,814 links in the reference drop); the longer links use the
PAS model below. For an isotropic UE, arrival angles, delays and polarisation do
not enter (\ref{eq:gcl}), so we do not generate them.

\emph{Laplacian PAS (design and dynamic study).} An AP cannot know the clusters of
its links, but it can know their statistics. For the spread-aware null design of
Section~\ref{sec:alg} and for the dynamic study of Section~\ref{sec:dynamic}, we
replace the cluster sum in (\ref{eq:gcl}) by the average of the pattern over a
Laplacian power angular spectrum around $\Omega_0$. It uses the rms spreads ASD and
ZSD of the link and the zenith offset, and we evaluate it on $9\times5$ directions
of equal probability, matched to the exact rms:
\begin{equation}
 g^{\mathrm{eff}}_b(u) = \frac{K}{K+1}\,g_b(\Omega_{0}) + \frac{1}{K+1}\,\frac{1}{45}\sum_{q=1}^{45} g_b(\Omega_q).
 \label{eq:geff}
\end{equation}
For the uniform tuned pattern the two models give the same received power on
average (median difference $-0.09$\,dB over the links in front of the APs). But
$g^{cl}$ scatters around $g^{\mathrm{eff}}$ by 3.1\,dB rms from link to link, and
the clusters of a NLOS link spread their power almost evenly over azimuth, without
the peak of the Laplacian at $\Omega_0$. In the reference model without angular
spread, $g_b(u) = g_b(\Omega_0)$.

\subsection{Throughput}
\label{sec:throughput}
The throughput of user $u$ is $r_u = B_{occ}\,\mathrm{se}(\mathrm{SINR}_u)/N_{a(u)}$,
where $B_{occ} = 190.08$\,MHz and $N_{a}$ is the number of users of AP $a$. The
users of an AP share its resources equally, which is the same as round robin, or
proportional fair without fast fading. The mapping $\mathrm{se}(\cdot)$ is the
attenuated and truncated Shannon bound of TR~38.803 clause~5.2.7,
Table~5.2.7-1 (Table~\ref{tab:params}): $\mathrm{se} = 0.6\log_2(1+\mathrm{SINR})$
between $-10$ and 30\,dB, zero below and constant above. In the static study
(Sections~\ref{sec:static} and \ref{sec:spread}) every user has a full buffer; the
dynamic study of Section~\ref{sec:dynamic} uses the file traffic described there.
Our main metric is the 5th percentile of the SINR and of the throughput of the
inner-hotspot users (the 5\,\% user). This is the interference-limited tail that
the nulls are meant to lift. We run ten independent drops (seeds) and report the
mean of the paired per-drop difference with its 95\,\% $t$-interval.

\begin{table*}[t]
\caption{Simulation Parameters.}
\label{tab:params}
\centering\footnotesize
\setlength\tabcolsep{5pt}
\begin{tabular}{@{}p{0.17\textwidth}p{0.47\textwidth}p{0.30\textwidth}@{}}
\toprule
Parameter & Value & Source\\
\midrule
\multicolumn{3}{@{}l}{\emph{Network}}\\
Macro layout & 19 sites, 3 sectors, ISD 500\,m (geometry only, separate carrier) & TR 38.901 Tab.~7.2-1\\
Hotspots & 4 per sector, radius $R = 40$\,m, 2/3 of the users & TR 36.842 Tab.~D-1\\
Users & 30 per sector, outdoor, $h_{UT} = 1.5$\,m; 84 inner hotspots counted & height: TR 36.842 Tab.~D-1; number: ours\\
APs & 4 per hotspot on a ring of $R + 10 = 50$\,m, $h = 10$\,m, aimed at the centre & height: TR 38.901 Tab.~7.2-1; layout: ours\\
Association & maximum received power, fixed for all schemes & ours\\
\midrule
\multicolumn{3}{@{}l}{\emph{Channel}}\\
Path loss, LOS, shadowing & UMi--Street Canyon; $\sigma_{SF} = 4$ / 7.82\,dB (LOS / NLOS) & TR 38.901 Tab.~7.4.1-1, 7.4.2-1\\
LOS correlation & 50\,m & TR 38.901 Tab.~7.6.3.1-2\\
Angular spread & ASD, ZSD, $K$, ZOD offset per link & TR 38.901 Tab.~7.5-6, 7.5-8\\
Clusters (evaluation) & 12 / 19 clusters $\times$ 20 rays, links $\le 150$\,m; PAS beyond & TR 38.901 cl.~7.5, steps 5--8\\
Spread model of the AP & Laplacian PAS, $9\times5$ directions (null design, dynamic study) & ours\\
\midrule
\multicolumn{3}{@{}l}{\emph{Radio}}\\
Channels & 8 / 4 / 2 of 200\,MHz between 8.25 and 10.32\,GHz; 60\,kHz, 264 RB & TS 38.104 Tab.~5.3.2-2 (assumption for FR3)\\
AP power & 30\,dBm per channel & TR 36.842 Tab.~D-1\\
ACLR / ACS & 39 / 33\,dB, 1st and 2nd adjacent channel & TS 38.104 Tab.~6.6.3.2-1/-2; TS 38.101-1 Tab.~7.5-2\\
Noise & $-174$\,dBm/Hz, UE noise figure 9\,dB & TR 38.901 Tab.~7.8-1\\
AP antenna & $4\times4$ LM array, 8 states, CST library; mixed states: model, floor 35\,dB (25--40\,dB checked) & Section~\ref{sec:array}\\
UE antenna & isotropic, 0\,dBi & ours\\
\midrule
\multicolumn{3}{@{}l}{\emph{Evaluation}}\\
Throughput & $0.6\log_2(1+\mathrm{SINR})$ between $-10$ and 30\,dB, equal sharing & TR 38.803 Tab.~5.2.7-1\\
Null design & own-user loss $\le 1$\,dB; 5-bit phase-shifter array as reference & ours\\
Statistics & 10 drops; paired differences, 95\,\% $t$-interval & ours\\
Traffic (dynamic) & FTP model 1: Poisson file arrivals, 10 files/s per active hotspot, 10\,MB per file (optional 0.5\,MB of TR 36.814 scaled from 10 to 200\,MHz); hotspots ON/OFF, mean 60 / 60\,s; 300\,s, step 20\,ms, warm-up 10\,s & TR 36.814 Tab.~A.2.1.3.1-1; size scaling and ON/OFF: ours\\
\bottomrule
\end{tabular}
\end{table*}
\section{Channel Selection, Detuning Nulls and Scheduling}
\label{sec:alg}

The same hardware is used in two ways. The uniform state of an AP selects its
channel, and a mixed state, with some elements detuned, places a null. We first
choose the channel plan with the tuned uniform patterns, and then we add the nulls
on top of it. Algorithm~\ref{alg:plan} summarises the plan and
Algorithm~\ref{alg:sched} the time-stepped scheduling of
Section~\ref{sec:dynamic}.

\subsection{Channel Selection as an Exact Potential Game}
\label{sec:dca}
Let $R_b(u,c) = P_t\,g_{c,c}(u)/L_{b,u}$ be the power of AP $b$ at user $u$ on
channel $c$ with the tuned uniform state, and let $\mathcal U_a$ be the users of
AP $a$. The coupling of AP $b$ into the users of AP $a$, and its symmetric
version, are
\begin{equation}
 w_{ab}(c) = \sum_{u\in\mathcal U_a}\frac{R_b(u,c)}{R_a(u,c)},\qquad M_{ab}(c) = w_{ab}(c) + w_{ba}(c).
\end{equation}
Each AP picks the channel with the lowest cost
$J_a(c) = \sum_{b\ne a:\,c_b=c} M_{ab}(c)$. This cost counts both the interference
the AP receives and the interference it causes. Because $M_{ab} = M_{ba}$, the
function
\begin{equation}
 \Phi(\mathbf c) = \tfrac12\sum_a\ \sum_{b\ne a:\,c_b = c_a} M_{ab}(c_a)
\end{equation}
changes by exactly $J_a(c') - J_a(c)$ when AP $a$ alone moves from $c$ to $c'$.
So the dynamic channel assignment (DCA) is an exact potential game: every move
that lowers the cost of one AP also lowers $\Phi$, and since the number of plans
is finite, the moves stop after a finite number of steps
\cite{monderer1996potential}. The APs move in random order, and an AP moves only
if its cost drops by more than a hysteresis $h = 2\,\%$, for at most 20 sweeps. In
the reference drop the DCA converges in 5--8 sweeps. The couplings $w_{ab}$ are
long-term powers, computed with the same gains as the SINR ($g^{cl}$ when the
channel has angular spread). We also tried a version in which each AP maximised
only the rate of its own users; it did not converge. Three simple rules serve as
references: reuse-1, random channels, and different channels for the four APs of
a hotspot.

\subsection{Detuning Nulls}
\label{sec:nulls}
Once the plan is fixed, every active AP $a$ on channel $c$ looks at the users that
other APs serve on the same channel in front of it. It selects the one it disturbs
most, relative to the useful signal of that user:
\begin{equation}
 v^\star_a = \arg\max_{v:\,c_{s(v)} = c,\ s(v)\ne a} \frac{I_a(v)}{S(v)} .
\end{equation}
It then chooses the element states $\mathbf S\in\{0,\dots,7\}^{16}$ that give the
lowest gain towards $v^\star_a$, while no own user loses more than $L = 1$\,dB:
\begin{equation}
 \min_{\mathbf S}\ \tilde g_{\mathbf S}(v^\star_a)\quad\text{s.t.}\quad
 \tilde g_{\mathbf S}(u) \ge g_{c,c}(u)\,10^{-L/10}\quad \forall u\in\mathcal U_a,
 \label{eq:nullprob}
\end{equation}
where $\tilde g_{\mathbf S}$ is the mixed-state model of Section~\ref{sec:array}
with the 35-dB floor. We solve this problem by coordinate descent on a penalised
cost: the gain at the victim in dB plus 50 times the constraint violation in dB.
Each element in turn takes the best of its eight states, for up to six sweeps,
from eight starting points (the tuned state and seven random changes of up to two
states). We keep a null only if it lowers the gain towards the victim by more than
0.5\,dB. In the codebook phase and amplitude go together: on the channel of
state~3, for example, the eight states give weights between $-6.4$ and 0\,dB with
phases from $-61^\circ$ to $+46^\circ$ (Fig.~\ref{fig:library}, right).

\emph{Spread-aware design.} With angular spread, a null designed on the geometric
direction is filled by the power that leaves the AP in other directions
(Section~\ref{sec:spread}). In the spread-aware design we replace every gain in
the victim rule and in (\ref{eq:nullprob}) by the effective gain $g^{\mathrm{eff}}$
of (\ref{eq:geff}). In this way the AP widens the null over the angular spread it
expects from the statistics of the link (ASD, ZSD, $K$), without knowing its
clusters. Each point of the problem is then described by its 46 directions, and
the cost is the weighted sum of their gains. As an upper bound, we also run the
same search on $g^{cl}$ itself.

\emph{Phase-shifter reference.} We apply the same victim, constraint, floor and
search to an array with a 5-bit phase shifter behind every element (unit
amplitude, 32 phases). The LM array and the phase-shifter array therefore differ
only in their codebook.

\emph{Power check.} Detuned elements are mismatched and radiate less, so part of a
null could simply be a lower transmit power. For every AP with a null we compute
the change of the radiated power over the front hemisphere,
$p_a = 10\log_{10}\big(\int g_{\mathbf S_a}\,d\Omega \big/ \int g_{c,c}\,d\Omega\big)$.
A ``back-off only'' scheme then applies $p_a$ to the uniform pattern of the same AP
on the same plan. If this scheme gained as much as the nulls, the gain would be
power control. Section~\ref{sec:static} shows that it does not.

\subsection{Time-Stepped Scheduling}
\label{sec:sched}
In the dynamic study (Section~\ref{sec:dynamic}) we apply the plan of
Algorithm~\ref{alg:plan} in three ways. \emph{Set-and-hold} computes one plan with
the positions of all users of all hotspots and keeps it. \emph{Tracking} re-plans
every $T_{re}$ with the users of the hotspots that are active at that moment,
starting from the previous plan. Every AP whose channel or states change is silent
for the switching time $T_{sw}$ of the liquid metal. \emph{Idle} tracking computes
the same plans but applies a change only when the AP has no file in service. The
re-planning period is $T_{re} = \max(1\,\mathrm s, 10\,T_{sw})$, so an AP is silent
for at most 10\,\% of the time, and the hysteresis of the DCA rises to
$\max(h, T_{sw}/T_{re})$. Every $\Delta t = 20$\,ms we compute the SINR of every
active file with the states applied at that moment, and the AP shares its
resources equally among its active files (Algorithm~\ref{alg:sched}).


\begin{algorithm}[t]
\caption{Network plan: channel selection and detuning nulls}\label{alg:plan}
\begin{algorithmic}[1]
\Require active users $\mathcal K_{act}$, serving AP $s(u)$, previous plan $(c^0_a, \mathbf S^0_a)$,
         frozen APs $\mathcal F$, hysteresis $h$, own-user loss limit $L = 1$\,dB
\Ensure  channel $c_a$ and element states $\mathbf S_a\in\{0,\dots,7\}^{16}$ of every AP $a$
\State $c_a \gets c^0_a$ for all $a$ \Comment{current plan; random channels at the first call}
\Repeat \Comment{DCA: best response, APs in random order}
  \For{each AP $a\notin\mathcal F$ with users in $\mathcal K_{act}$}
    \State $J_a(k) \gets \sum_{b\neq a:\,c_b=k,\ b \text{ active}}\big(w_{ab}+w_{ba}\big)$ for every channel $k$
           \Comment{$w_{ab}$: I/S of $b$ on the users of $a$}
    \State $k^\star \gets \arg\min_k J_a(k)$
    \If{$J_a(k^\star) < (1-h)\,J_a(c_a)$} $c_a \gets k^\star$ \EndIf
  \EndFor
\Until{no AP changes its channel (at most 20 sweeps)} \Comment{exact potential game}
\For{each AP $a\notin\mathcal F$ with users}
  \State $v^\star_a \gets \arg\max_{v:\,c_{s(v)}=c_a,\ s(v)\neq a} I_a(v)/S(v)$
         \Comment{most-disturbed foreign user in front of $a$}
  \If{first call \textbf{or} $c_a \neq c^0_a$ \textbf{or} $v^\star_a$ changed}
    \State $\mathbf S_a \gets \arg\min_{\mathbf S}\ \tilde g_{\mathbf S}(v^\star_a)$
           s.t.\ $\tilde g_{\mathbf S}(u)\ge g_{c_a,c_a}(u)\,10^{-L/10}\ \forall u: s(u)=a$
           \Comment{coordinate descent, 8 starts}
    \State keep $\mathbf S_a$ only if it suppresses $v^\star_a$ by more than 0.5\,dB, else uniform tuned state
  \Else
    \State $\mathbf S_a \gets \mathbf S^0_a$ \Comment{keep the previous states}
  \EndIf
\EndFor
\end{algorithmic}
\end{algorithm}

\begin{algorithm}[t]
\caption{Time-stepped downlink scheduling with reconfiguration}\label{alg:sched}
\begin{algorithmic}[1]
\Require policy $\in\{\text{static},\text{track},\text{idle}\}$, switching time $T_{sw}$, step $\Delta t$,
         re-planning period $T_{re}$, file size $F$
\State $T_{re}\gets\max(T_{re},10\,T_{sw})$, $h\gets\max(h,T_{sw}/T_{re})$ \Comment{LM only}
\State plan $\gets$ Alg.~\ref{alg:plan} with all user positions; \textbf{if} static: $T_{re}\gets\infty$
\State \textbf{if} track or idle: plan $\gets$ Alg.~\ref{alg:plan} with the users of the hotspots ON at $t=0$
\State applied $\gets$ plan; $t_{mute}(a)\gets 0$; next $\gets T_{re}$
\For{$t = \Delta t, 2\Delta t, \dots, T$}
  \State add the files that arrived in $(t-\Delta t, t]$ as sessions with $F$ bits left
  \If{$t \ge$ next} \Comment{re-planning}
    \State next $\gets$ next $+\,T_{re}$
    \State plan $\gets$ Alg.~\ref{alg:plan} with the users of the hotspots ON at $t$,
           previous plan, $\mathcal F=\{a: t_{mute}(a)>t\}$
    \If{policy = track}
      \For{each AP $a$ whose channel or states changed}
        \State applied$(a)\gets$ plan$(a)$; $t_{mute}(a)\gets t+T_{sw}$ \Comment{LM: silent while switching}
      \EndFor
    \Else
      \State mark the changed APs as pending \Comment{idle}
    \EndIf
  \EndIf
  \If{policy = idle}
    \For{each pending AP $a$ with no session}
      \State applied$(a)\gets$ plan$(a)$; $t_{mute}(a)\gets t+T_{sw}$; clear pending
    \EndFor
  \EndIf
  \State $\mathcal A\gets\{a:\ a \text{ has}\ge1\ \text{session},\ t_{mute}(a)\le t\}$
         \Comment{transmitting APs}
  \For{each session $u$ with serving AP $a=s(u)$}
    \State $\mathrm{SINR}_u \gets S_u\big/\big(\sum_{b\in\mathcal A\setminus\{a\}} W_{ub} + N_0\big)$
           \Comment{co- and adjacent-channel, applied states}
    \State $r_u \gets B_{occ}\,se(\mathrm{SINR}_u)/n_a$ if $a\in\mathcal A$, else $0$
           \Comment{$n_a$ sessions share $a$ equally}
    \State bits left $\gets$ bits left $- r_u\,\Delta t$
    \If{bits left $\le 0$} record $\mathrm{UPT}_u = F/(t_{c,u}-t_{0,u})$, remove $u$ \EndIf
  \EndFor
\EndFor
\end{algorithmic}
\end{algorithm}
\section{Static Results}
\label{sec:static}

In this section we use the model without angular spread, so a null placed in a
direction is fully seen there. Section~\ref{sec:spread} removes this assumption.
We simulate ten drops with 420 inner users each. Every scheme uses the same drops
and the same association, and all null schemes use the same DCA plan.

\subsection{Channel Selection}
The DCA plan lifts the 5\,\% SINR to 20.4, 12.0 and 2.4\,dB with 8, 4 and 2
channels (pooled over the drops). For comparison, reuse-1 gives $-2.2$\,dB, and
different channels for the four APs of a hotspot give 7.5, 4.0 and $-0.5$\,dB.
With two channels the network is strongly limited by interference; with eight it
is not. There, the 5\,\% user is limited by sharing its AP with other users rather
than by interference, so nulls have little to offer. We measure all further gains
against this DCA plan, which is the same for the wideband antenna and for the
uniform LM array.

\begin{figure}[t]
\centering
\figfile{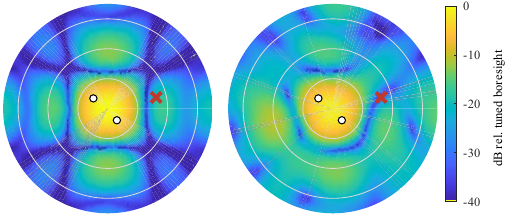}{\columnwidth}{polar null maps -- paper\_fig3.m}
\caption{Pattern of one AP in its local frame (radius: $\theta$ from boresight,
grey circles at $\theta = 20^\circ, 40^\circ, 60^\circ$; angle: $\phi$), reference
drop, 4 channels, channel of state~2. Left: uniform tuned state. Right: mixed
state chosen by the null search. Cross: the victim, a user of a neighbouring
hotspot on the same channel; white dots: own users. Colour: gain relative to the
tuned boresight [dB].}
\label{fig:null}
\end{figure}

\subsection{Detuning Nulls}
Fig.~\ref{fig:null} shows one AP of the reference drop (4 channels). With the
uniform pattern, the gain towards the victim ($\theta = 33.2^\circ$,
$\phi = 13.0^\circ$) is $-19.7$\,dB relative to the boresight. The mixed state
chosen by the search uses six of the eight states over the 16 elements. It opens a
valley at the victim close to the floor ($-34.3$\,dB) and keeps the main lobe that
covers the own users (own-user loss 0.95\,dB). Over the ten drops, 591--611 of the
625 active APs place a null (median per drop). The median suppression towards the
victim is 11.3--12.3\,dB with the LM codebook and 18.2--19.1\,dB with a 5-bit
phase-shifter (PS) array, at a median own-user loss of 0.94--0.95\,dB.

\begin{figure*}[t]
\centering
\figfile{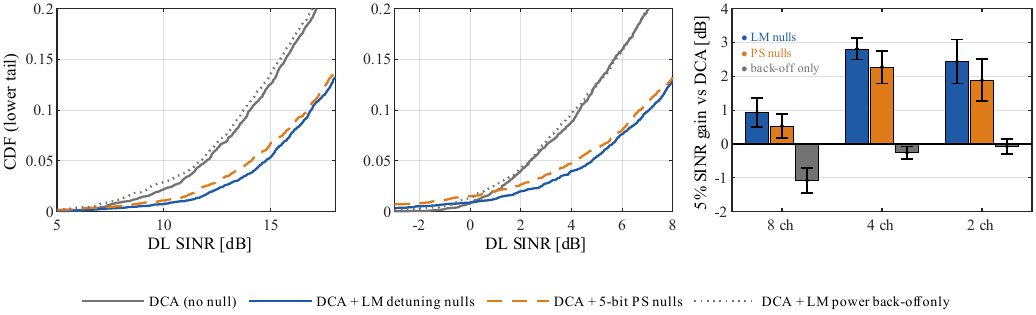}{\textwidth}{SINR CDFs 4 and 2 channels + paired 5\,\% SINR gain with CI -- paper\_fig4.m}
\caption{Static results without angular spread, ten drops. Left and center: lower
tail of the DL SINR of the inner-hotspot users with 4 and 2 channels: DCA, DCA
with LM detuning nulls, with 5-bit phase-shifter nulls, and with the
radiated-power reduction of the LM nulls applied to the uniform pattern (back-off
only). Right: paired per-drop gain of the 5\,\% SINR against DCA, mean and
95\,\% interval.}
\label{fig:static}
\end{figure*}

Fig.~\ref{fig:static} and Table~\ref{tab:static} show the gains. The LM nulls raise
the 5\,\% SINR by 0.93 [0.50, 1.35], 2.81 [2.50, 3.12] and 2.44 [1.78, 3.09]\,dB
with 8, 4 and 2 channels (paired mean and 95\,\% interval), and the 5\,\%
throughput by 5.2, 12.8 and 26.5\,\%. The gain is largest where the network is
limited by interference (4 and 2 channels), and small with 8 channels, where the
tail is set by sharing.

\emph{Not power control.} If we apply only the radiated-power reduction of the LM
nulls to the uniform patterns, the 5\,\% SINR changes by $-1.08$, $-0.26$ and
$-0.07$\,dB. Lowering the power of the APs does not help the tail, so the gain of
the nulls comes from their direction.

\emph{LM against phase shifters.} With the same rule, the PS array gains 0.53, 2.27
and 1.88\,dB. The LM array is better by 0.40 [0.09, 0.70], 0.54 [0.19, 0.89] and
0.55 [0.31, 0.80]\,dB, even though the phase shifters make deeper nulls at the
victim. To check that this is not a limit of our search, we repeated the ten drops
with a much larger search for both arrays: 32 instead of 8 starts, 12 instead of 6
sweeps, and phase-shifter starts from any phase. The LM gains move by at most
0.2\,dB and the PS gains by at most 0.6\,dB. The LM array stays better with 8 and
4 channels ($+0.41$ [0.15, 0.66] and $+0.70$ [0.23, 1.18]\,dB), but with 2 channels
the two arrays are equal ($+0.10$ [$-0.20$, 0.40]\,dB). A deeper null at one victim
does not always mean a better tail: the SINR of a user depends on all the APs
around it, not only on the AP that chose it as victim. For the median user the two
arrays are equal (Table~\ref{tab:static}).

\emph{Depth of the nulls.} The CST check of Section~\ref{sec:array} shows that, in
the geometric direction, the real nulls are about 4\,dB shallower than in the
model. We therefore repeated the ten drops with the depth limit of the model at 25,
30 and 40\,dB instead of 35\,dB. With 4 and 2 channels the LM gain is 2.17 and
1.88\,dB at 25\,dB, 2.23 and 2.20\,dB at 30\,dB, and 2.76 and 2.57\,dB at 40\,dB;
with 8 channels it stays between 0.93 and 1.15\,dB. So a shallower limit lowers the
gain by up to 0.6\,dB, but the gain stays clearly positive, and the LM array stays
at least as good as the PS array (LM $-$ PS between $+0.21$ and $+0.60$\,dB). With
angular spread (design B, Section~\ref{sec:spread}) the gain changes by less than
0.3\,dB over the same range.

\begin{table*}[t]
\caption{Static Results: Paired Per-Drop Gain Against DCA, Mean [95\,\% Interval], Ten Drops. Depth Limit 35\,dB and 8 Starts, 6 Sweeps Unless Stated.}
\label{tab:static}
\centering\footnotesize
\setlength\tabcolsep{4pt}
\begin{tabular}{@{}llccc@{}}
\toprule
Channel / null design & Quantity & 8 channels & 4 channels & 2 channels\\
\midrule
No angular spread & DCA: 5\,\% SINR [dB] / 5\,\% throughput [Mbit/s] & 20.4 / 205.9 & 12.0 / 148.1 & 2.4 / 62.7\\
 & LM nulls, 5\,\% SINR [dB] & $+0.93$ [0.50, 1.35] & $+2.81$ [2.50, 3.12] & $+2.44$ [1.78, 3.09]\\
 & PS nulls, 5\,\% SINR [dB] & $+0.53$ [0.17, 0.89] & $+2.27$ [1.79, 2.76] & $+1.88$ [1.26, 2.50]\\
 & LM $-$ PS, 5\,\% SINR [dB] & $+0.40$ [0.09, 0.70] & $+0.54$ [0.19, 0.89] & $+0.55$ [0.31, 0.80]\\
 & LM $-$ PS, larger search [dB] & $+0.41$ [0.15, 0.66] & $+0.70$ [0.23, 1.18] & $+0.10$ [$-0.20$, 0.40]\\
 & LM nulls, limit 25 / 30 / 40\,dB [dB] & $+1.06$ / $+0.99$ / $+1.15$ & $+2.17$ / $+2.23$ / $+2.76$ & $+1.88$ / $+2.20$ / $+2.57$\\
 & back-off only, 5\,\% SINR [dB] & $-1.08$ [$-1.45$, $-0.70$] & $-0.26$ [$-0.44$, $-0.07$] & $-0.07$ [$-0.29$, 0.15]\\
 & LM / PS nulls, 5\,\% throughput [\%] & $+5.2$ / $+3.0$ & $+12.8$ / $+9.5$ & $+26.5$ / $+22.2$\\
\midrule
3GPP clusters & DCA: 5\,\% SINR [dB] / 5\,\% throughput [Mbit/s] & 18.6 / 192.9 & 9.7 / 127.5 & 0.5 / 46.8\\
\quad A: geometric null & LM / PS nulls, 5\,\% SINR [dB] & $+0.30$ / $-0.37$ & $+1.13$ / $+0.87$ & $+1.13$ / $+0.47$\\
\quad B: null on the PAS & LM nulls, 5\,\% SINR [dB] & $+0.97$ [0.64, 1.31] & $+2.29$ [1.87, 2.71] & $+1.95$ [1.58, 2.32]\\
 & PS nulls, 5\,\% SINR [dB] & $+0.92$ [0.44, 1.40] & $+2.60$ [2.15, 3.04] & $+1.94$ [1.55, 2.32]\\
 & LM $-$ PS, 5\,\% SINR [dB] & $+0.06$ [$-0.36$, 0.47] & $-0.31$ [$-0.55$, $-0.07$] & $+0.01$ [$-0.52$, 0.54]\\
 & LM $-$ PS, larger search [dB] & $+0.16$ [$-0.27$, 0.58] & $-0.07$ [$-0.53$, 0.39] & $+0.01$ [$-0.41$, 0.44]\\
 & LM nulls, limit 25 / 30 / 40\,dB [dB] & $+0.90$ / $+1.00$ / $+1.01$ & $+2.03$ / $+2.16$ / $+2.31$ & $+1.77$ / $+1.99$ / $+2.08$\\
 & back-off only, 5\,\% SINR [dB] & $-0.76$ & $-0.05$ & $-0.13$\\
 & LM / PS nulls, 5\,\% throughput [\%] & $+3.3$ / $+4.3$ & $+18.3$ / $+17.7$ & $+40.9$ / $+39.1$\\
\quad C: null on the clusters & LM / PS nulls, 5\,\% SINR [dB] & $+1.17$ / $+0.88$ & $+2.45$ / $+2.96$ & $+2.28$ / $+2.16$\\
\bottomrule
\end{tabular}
\end{table*}
\section{Robustness to Angular Spread}
\label{sec:spread}

A null is a narrow feature, but in a real channel the signal does not leave the AP
along one line. In this section we repeat the static study on the same ten drops,
now with the cluster model of Section~\ref{sec:spread_model} as the channel. We
compare three null designs: (A) the geometric null of Section~\ref{sec:static};
(B) a spread-aware null designed on the Laplacian $g^{\mathrm{eff}}$, i.e., on what
the AP can know; and (C) the same search on the clusters themselves, an upper bound
that assumes the AP knows them. The DCA plan is the same in all three designs.

\begin{figure*}[t]
\centering
\figfile{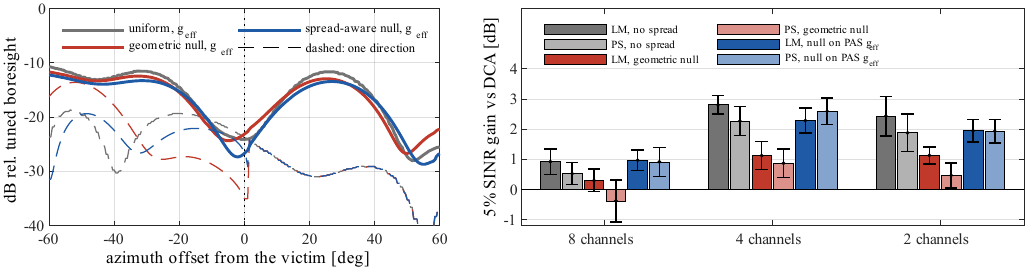}{\textwidth}{azimuth cut through a victim; paired 5\,\% SINR gain, clusters -- paper\_fig5.m}
\caption{Angular spread at the AP. Left: azimuth cut through the NLOS victim of
one AP (reference drop, 4 channels, ASD of the victim link $62^\circ$): uniform
pattern, geometric null and spread-aware null, as the gain in one direction
(dashed) and as the effective gain through the angular spread of the victim link
(solid; Laplacian PAS). Right: paired per-drop gain of the 5\,\% SINR against DCA
on the 3GPP cluster channel, ten drops, mean and 95\,\% interval: without angular
spread (reference), geometric null (design A) and null designed on the Laplacian
$g^{\mathrm{eff}}$ (design B); LM (dark) and 5-bit phase shifters (light).}
\label{fig:spread}
\end{figure*}

\subsection{Null Filling}
Fig.~\ref{fig:spread} (left) shows what happens at one AP. The geometric null is
deep in the direction of the victim ($-35.0$\,dB relative to the boresight, against
$-23.8$\,dB for the uniform pattern). But it is a narrow notch, and the tuning that
makes it raises the pattern a few degrees away. Seen through the angular spread of
the victim link, the AP is then slightly \emph{louder} than with the uniform
pattern ($-23.1$ against $-24.1$\,dB). The spread-aware design accepts a shallow
value in the direction of the victim ($-26.6$\,dB), but it lowers the whole arc
and gives $-26.7$\,dB through the spread. Over the ten drops on the cluster
channel, with the geometric design and 4 channels, the median suppression of the
victim is only 4.0\,dB (LM) and 4.6\,dB (PS), against 11.3 and 18.6\,dB in the
geometric direction.

\subsection{Spread-Aware Nulls on the 3GPP Channel}
Fig.~\ref{fig:spread} (right) and Table~\ref{tab:static} show the gains. With the
geometric design, the LM gain falls to 1.13\,dB with both 4 and 2 channels, i.e.,
to 40--46\,\% of its value without spread, and it is not significant with 8
channels ($+0.30$ [$-0.07$, 0.68]\,dB). The spread-aware design brings it back:
$+2.29$ [1.87, 2.71] and $+1.95$ [1.58, 2.32]\,dB with 4 and 2 channels (81 and
80\,\% of the gain without spread) and $+0.97$\,dB with 8 channels. The 5\,\%
throughput rises by 18.3 and 40.9\,\%. These results rest on the model, and the
CST check of Section~\ref{sec:array} supports it here: through the angular spread
of the cluster channel, model and CST agree within 0.5\,dB in the median. With a
depth limit of 25 to 40\,dB instead of 35\,dB, the gains change by less than
0.3\,dB (Table~\ref{tab:static}).

The design model (the Laplacian PAS) is not the same as the channel (the
clusters). If we evaluate the same design on the PAS itself, we get almost the same
values ($+2.30$ and $+2.00$\,dB), so this mismatch costs nothing. Knowing the
clusters (design C) adds only 0.16 and 0.33\,dB for LM: the AP needs the
statistics of the angular spread, not the exact channel. The power check still
holds: the back-off alone changes the 5\,\% SINR by $-0.76$, $-0.05$ and
$-0.13$\,dB.

With the spread-aware design, the LM array comes close to the PS array in SINR:
LM $-$ PS is between $-0.31$ and $+0.06$\,dB, and only the $-0.31$\,dB with
4 channels is significant. The 5\,\% throughput is also close ($+18.3$ /
$+40.9$\,\% against $+17.7$ / $+39.1$\,\%), even though the phase shifters still
suppress the victim more (median $-10.2$ against $-5.7$\,dB on $g^{cl}$,
4 channels). With the geometric design the LM array is the more robust of the two
($+0.26$ to $+0.68$\,dB). The remaining difference in null depth comes from the
codebook, not from the search. We repeated the ten drops with a much larger search
for both arrays (32 instead of 8 starts, 12 instead of 6 sweeps, and phase-shifter
starts from any phase). With 4 channels the LM suppression deepens only from
$-5.7$ to $-6.0$\,dB and the PS suppression from $-10.2$ to $-11.0$\,dB, and the
gains move by at most 0.2\,dB: $+1.09$, $+2.42$ and $+2.15$\,dB for LM against
$+0.93$, $+2.49$ and $+2.13$\,dB for PS. LM $-$ PS is now $+0.16$ [$-0.27$, 0.58],
$-0.07$ [$-0.53$, 0.39] and $+0.01$ [$-0.41$, 0.44]\,dB, so with a good search the
two arrays are equal, and the $-0.31$\,dB above is not significant any more.

\emph{Distance limit of the clusters.} If we move the 150-m limit of the cluster
links to 100 or 250\,m, the gains of one drop change by $-0.6$ to $+1.0$\,dB,
without a trend. This is of the same order as a new draw of the clusters at
150\,m (0.2--0.7\,dB), so the conclusions do not depend on this limit.
\section{Dynamic Results: How Fast Must the Array Be?}
\label{sec:dynamic}

In the static study, the plan of an AP is computed for the users it serves. In a
real network the load moves, and a reconfigurable array could follow it. In this
section we ask whether it should, and how fast the liquid metal would have to be.

\emph{Traffic.} Every hotspot switches between active and idle periods of
exponential length with a mean of 60\,s. While it is active, files of 10\,MB
arrive at Poisson times, 10 files/s per hotspot, each for a user of the hotspot
chosen at random. This is FTP model~1 of TR~36.814 (Table~\ref{tab:params}); we take
its optional file size of 0.5\,MB and scale it from a 10-MHz to a 200-MHz channel.
The UPT defined below is also the user throughput of that model. The AP of the user serves the
file, each AP shares its resources equally among its files, and the user-perceived
throughput (UPT) of a file is its size divided by its duration. Each seed
simulates 300\,s in steps of 20\,ms. We do not count files that arrive in the first
10\,s (warm-up) or are not finished at the end. In every case at least 99.0\,\% of
the files finish (median 99.8\,\%). The few unfinished files are probably slow
ones, so the 5\,\% UPT may be slightly optimistic, but by at most 1\,\% of the
files. Our main metric is the 5\,\% UPT
over all files of the inner hotspots, and gains are paired per seed. For the
angular spread the dynamic study uses the Laplacian PAS
(Section~\ref{sec:spread_model}); in the static study the PAS and the clusters gave
almost the same gains.

\emph{Policies.} \emph{Wideband static}: a fixed DCA plan with a wideband antenna
and no nulls. \emph{Wideband tracking}: the wideband antenna re-plans its channels
every second; a wideband AP can retune its radio at no cost. \emph{LM and PS
set-and-hold}: one plan with nulls for all user positions, kept fixed. \emph{LM
tracking}: re-planning every $T_{re} = \max(1\,\mathrm s, 10\,T_{sw})$ with the
users of the active hotspots; each AP that changes is silent for $T_{sw}$.
\emph{LM idle tracking}: the same, but an AP applies a change only when it is idle
(Section~\ref{sec:sched}).

\begin{figure*}[t]
\centering
\figfile{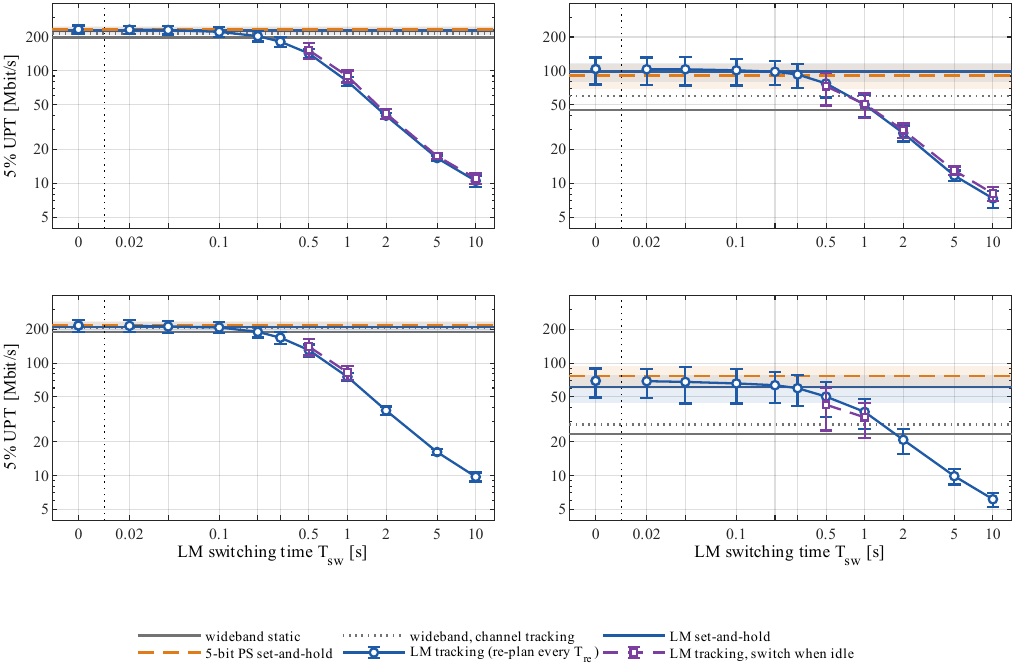}{\textwidth}{5\,\% UPT versus $T_{sw}$ -- paper\_fig6.m}
\caption{5\,\% user-perceived throughput versus the switching time of the liquid
metal, 10 files/s per active hotspot, mean over ten seeds and 95\,\% interval of
the mean. Top row: without angular spread; bottom row: with angular spread and
nulls designed on $g^{\mathrm{eff}}$. Left: 4 channels; right: 2 channels. Lines:
static references (shaded: 95\,\% interval of LM and PS set-and-hold). The ideal
point $T_{\mathrm{sw}} = 0$ is shown separately on the left.}
\label{fig:dynamic}
\end{figure*}

\subsection{Set-and-Hold}
Without angular spread, the LM set-and-hold plan raises the 5\,\% UPT by 17.7
[4.2, 31.3]\,\% (4 channels) and 148.6 [74.5, 222.7]\,\% (2 channels) against the
wideband static plan (Fig.~\ref{fig:dynamic}, Table~\ref{tab:dynamic}). This is
two to five times the gain of a wideband antenna that re-plans its channels every
second (8.9 and 32.1\,\%). So the benefit comes from the nulls of each AP, not from
following the load with the channels. Without spread, the LM and PS set-and-hold
plans are close (LM/PS $-1.9$\,\% with 4 channels, small but significant;
$+13.8$\,\% with 2, not significant). With angular spread, the phase shifters keep a clear advantage
in the tail of the dynamic study ($-4.1$ [$-7.1$, $-1.1$]\,\% and $-19.9$
[$-31.1$, $-8.7$]\,\%), and the LM array reaches 70 and 73\,\% of their gain. With
two channels and spread the reference is very low (23\,Mbit/s), which makes the
percentages large; in absolute terms the LM plan gives 61\,Mbit/s and the PS plan
77\,Mbit/s to the 5\,\% file.

\subsection{Tracking and the Switching Time}
If switching were free, tracking the load would add almost nothing. With
$T_{sw} = 0$, LM tracking is 2.5 [0.4, 4.6]\,\% above set-and-hold with 4 channels
without spread, 2.3 [$-0.4$, 5.0]\,\% with spread, and not significantly different
with 2 channels. The load of a hotspot changes over tens of seconds, while the plan
for all positions is already good for any subset of them. With a real switching
time, tracking loses. With 4 channels the break-even is at $T_{sw}\approx 0.1$\,s
($-2.8$ and $-1.4$\,\%, not significant); beyond it the loss grows quickly
($-11.1$ and $-9.8$\,\% at 0.2\,s, $-37$ to $-38$\,\% at 0.5\,s, $-64$\,\% at
1\,s). With 2 channels the break-even lies between 0.3 and 0.5\,s. Applying the
changes only when an AP is idle gives about the same 5\,\% UPT as tracking and does
not rescue it (Fig.~\ref{fig:dynamic}).

So hardware that switches in milliseconds buys the network at most 2--3\,\% in
the 5\,\% UPT: the point $T_{sw} = 20$\,ms, one step of the simulation, is within
the interval of set-and-hold. For any switching time above about 0.1\,s, the policy
that serves the tail best is set-and-hold: compute the plan for the deployment,
hold it, and re-plan only when the deployment changes (new APs, a new channel plan,
a day/night pattern). On that time scale a switching time of seconds does not
matter. For the deployment and traffic we study, slow reconfiguration is therefore
sufficient, and this mode suits liquid metal, which holds its state at no power.

\begin{figure*}[t]
\centering
\figfile{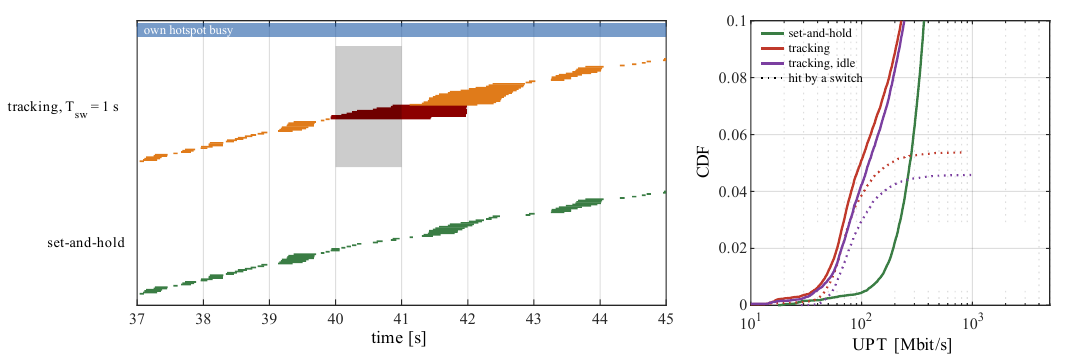}{\textwidth}{timeline of one AP and lower tail -- paper\_fig7.m}
\caption{Why tracking loses, reference drop, 4 channels, 10 files/s, angular
spread (PAS, null on $g^{\mathrm{eff}}$), 120~s. Left: files served by one AP from
arrival to completion with set-and-hold (bottom) and tracking with
$T_{\mathrm{sw}} = 1$~s (top); grey: the AP is silent while switching; dark red:
the file caught by the silence. Right: lower tail of the UPT of all files;
dotted: the files hit by a switch.}
\label{fig:trace}
\end{figure*}

\emph{Mechanism.} Fig.~\ref{fig:trace} follows one AP. A re-plan that changes a
null makes the AP silent for $T_{sw}$; the file in service at that moment waits,
and its UPT collapses. We ran the reference drop for 120\,s (4 channels,
$T_{sw} = 1$\,s). Only 5.4\,\% of the files are hit by a switch, and the APs are
silent 1.7\,\% of the time. But 76\,\% of the files below the 5\,\% point of the
tracking policy are hit ones: the 5\,\% UPT falls from 273 to 98\,Mbit/s, while the
median moves little (953 against 882\,Mbit/s). Switching only when the AP is idle
does not avoid this. With 10 files/s per active hotspot an AP serves a new file
every few tenths of a second, so a switch that starts in an idle moment is usually
caught by the next file (4.6\,\% of the files hit, 5\,\% UPT 116\,Mbit/s). With the
idle policy, 68\,\% of the files below the 5\,\% point are still hit by a switch
(76\,\% with tracking). Because idle switching applies the new plan AP by AP, the
network spends some time between the old and the new plan. This effect is small:
APs with a pending change give 5\,\% of the interference of the tail files (2.5\,\%
for the other files) and lower their mean SINR by 0.6\,dB.

\begin{table*}[t]
\caption{Dynamic Results: 5\,\% UPT, Paired Per-Seed Change, Mean [95\,\% Interval], Ten Seeds, 10 Files/s.}
\label{tab:dynamic}
\centering\footnotesize
\setlength\tabcolsep{4pt}
\begin{tabular}{@{}lcccc@{}}
\toprule
 & \multicolumn{2}{c}{No angular spread} & \multicolumn{2}{c}{Angular spread (PAS), null on $g^{\mathrm{eff}}$}\\
\cmidrule(lr){2-3}\cmidrule(lr){4-5}
 & 4 channels & 2 channels & 4 channels & 2 channels\\
\midrule
Wideband static, 5\,\% UPT [Mbit/s] & 198.9 & 44.9 & 188.3 & 23.3\\
\multicolumn{5}{@{}l}{\emph{Change against wideband static [\%]}}\\
Wideband tracking & $+8.9$ [1.2, 16.5] & $+32.1$ [7.7, 56.6] & $+8.9$ [7.3, 10.5] & $+16.4$ [$-4.4$, 37.1]\\
LM set-and-hold & $+17.7$ [4.2, 31.3] & $+148.6$ [74.5, 222.7] & $+12.9$ [6.9, 18.9] & $+222.0$ [110.0, 334.0]\\
PS set-and-hold & $+20.1$ [5.8, 34.5] & $+117.7$ [79.5, 156.0] & $+18.3$ [7.9, 28.7] & $+306.0$ [165.9, 446.2]\\
LM / PS set-and-hold $-1$ & $-1.9$ [$-3.3$, $-0.5$] & $+13.8$ [$-9.6$, 37.3] & $-4.1$ [$-7.1$, $-1.1$] & $-19.9$ [$-31.1$, $-8.7$]\\
\multicolumn{5}{@{}l}{\emph{LM tracking against LM set-and-hold [\%]}}\\
$T_{sw} = 0$ (ideal) & $+2.5$ [0.4, 4.6] & $+3.7$ [$-12.8$, 20.1] & $+2.3$ [$-0.4$, 5.0] & $+14.4$ [$-4.6$, 33.4]\\
$T_{sw} = 0.02$\,s & $+1.9$ [$-0.3$, 4.1] & $+2.9$ [$-13.5$, 19.3] & $+1.7$ [$-1.1$, 4.4] & $+13.5$ [$-5.5$, 32.4]\\
$T_{sw} = 0.1$\,s & $-2.8$ [$-6.1$, 0.6] & $+0.7$ [$-13.2$, 14.6] & $-1.4$ [$-3.9$, 1.0] & $+8.3$ [$-19.2$, 35.8]\\
$T_{sw} = 0.2$\,s & $-11.1$ [$-14.8$, $-7.3$] & $-1.1$ [$-13.7$, 11.5] & $-9.8$ [$-12.8$, $-6.9$] & $+4.9$ [$-19.1$, 29.0]\\
$T_{sw} = 0.5$\,s & $-37.3$ [$-39.0$, $-35.6$] & $-22.6$ [$-31.9$, $-13.4$] & $-38.0$ [$-41.1$, $-34.9$] & $-17.7$ [$-39.2$, 3.9]\\
$T_{sw} = 1$\,s & $-64.6$ [$-66.9$, $-62.2$] & $-49.7$ [$-54.6$, $-44.8$] & $-63.8$ [$-66.0$, $-61.7$] & $-39.2$ [$-52.3$, $-26.2$]\\
\bottomrule
\end{tabular}
\end{table*}
\section{Discussion}
\label{sec:discussion}

\emph{Why liquid metal.} The method of this paper does not depend on liquid
metal. Any element that can be detuned gives a codebook of the same kind, and the
DCA and the null search work the same way. What decides the choice of technology
is the time scale. Section~\ref{sec:dynamic} shows that the network gains most
from a plan that is set once and then held. So the important cost is not how fast
an element switches, but what it costs to \emph{hold} a state. Table~\ref{tab:tech}
compares the usual options. PIN diodes switch fast but need a DC bias, and PIN
diodes and varactors are non-linear \cite{ramahatla2022review}. RF-MEMS have low
loss, but they need high control voltages \cite{ramahatla2022review,
iannacci2020rfmems} and often a continuous voltage to stay in their state
\cite{gough2014electrowetting}; in a measured RF-MEMS phase shifter the losses were
5--7\,dB higher than in simulation \cite{iannacci2020rfmems}. Active phase shifters
draw more DC power and passive ones have higher insertion loss
\cite{gharsalli2026phaseshifter}. Liquid metal is slow, but it keeps its position
with no power \cite{gough2014electrowetting}. For a plan that changes only with
the deployment, this is the property that matters.

\emph{Holding power is not total energy.} Liquid metal needs no power to hold a
state, but moving the metal needs a pump or an electrowetting driver and a
controller. We did not quantify this energy, nor the power of the control
electronics of the other technologies. With set-and-hold, the metal moves only
when the plan changes, so this energy is spent rarely; still, we do not claim a
system-level energy advantage. Both the LM and the PS array need the same 16-way
splitter, so its loss does not change the comparison.

\emph{Losses.} Losses decide whether a reconfiguration is worth it
\cite{ghassemiparvin2020payoffs}. In our array the metals and the substrate lose
about 5\,\% of the power (radiation efficiency 94--95\,\%, Section~\ref{sec:array}),
and the whole array reflects at most 4.8--7.7\,\% of the power over a channel.
Both effects are in the full-wave patterns, so all network results already include
them.

\begin{table*}[t]
\caption{Reconfiguration Technologies for Pattern and Frequency Control (Literature and This Work).}
\label{tab:tech}
\centering\footnotesize
\setlength\tabcolsep{4pt}
\begin{tabular}{@{}>{\raggedright\arraybackslash}p{0.13\textwidth}>{\raggedright\arraybackslash}p{0.25\textwidth}>{\raggedright\arraybackslash}p{0.17\textwidth}>{\raggedright\arraybackslash}p{0.30\textwidth}>{\raggedright\arraybackslash}p{0.08\textwidth}@{}}
\toprule
Technology & Holding a state & Switching & Loss and linearity & Ref.\\
\midrule
PIN diode & DC bias (``high DC bias'') & ``high tuning speed'' & ``non-linear''; ``high loss at mm-wave bands'' & \cite{ramahatla2022review, gharsalli2026phaseshifter}\\
Varactor & bias network (``complex bias circuitry'') & -- & ``non-linear'', ``low dynamic range''; ``continuous tuning'' & \cite{ramahatla2022review}\\
RF-MEMS & continuous actuation voltage; pull-in 28--38\,V & ``slow switching speed'' & ``low insertion loss'', ``high linearity''; measured loss 5--7\,dB above simulation & \cite{ramahatla2022review, iannacci2020rfmems, gough2014electrowetting}\\
Phase shifters & active: ``higher DC consumption'' & -- & active: ``degraded linearity''; passive: ``higher insertion losses'' & \cite{gharsalli2026phaseshifter}\\
\midrule
Liquid metal (this work) & no power once the metal is in place & hundreds of ms (metal repositioning) & radiation efficiency 94--95\,\%; no phase shifter, switch or bias network & \cite{gough2014electrowetting}, Sec.~\ref{sec:array}\\
\bottomrule
\end{tabular}
\end{table*}

\emph{Limitations.} Our study has several limits, which we state openly.
(i) Users are stationary within a drop, and each user keeps the same AP in all
schemes. With moving users the interference geometry changes faster, and a joint
choice of AP and nulls could change the gains; our conclusions hold for stationary
users.
(ii) We average the fast fading over a file. This is reasonable when a file lasts
many coherence times, but it hides the fading seen by very short files.
(iii) The spread-aware design assumes that the AP knows the large-scale parameters
of the link to the victim (ASD, ZSD, $K$). These change slowly and could be
learned over time, but we did not model how they are estimated.
(iv) The radio requirements (numerology, ACLR, ACS) come from FR1 and FR2 tables,
since none exist yet for the upper mid-band, and we study one band, 8.25 to
10.32\,GHz.
(v) The CST model is the bare array, without the cover and the fluid channels.
(vi) We checked the mixed-state model against CST on 29 states: five designed by
hand and 24 chosen by the network, at the centre and the edges of the channel. It
agrees well through the angular spread, but in the geometric direction its nulls
are about 4\,dB deeper than in CST, and it misses the coupling between
neighbouring elements in very different states (one of the 24 states). The results
without angular spread are therefore somewhat optimistic; with a shallower depth
limit their gain is up to 0.6\,dB lower (Section~\ref{sec:static}). Also, the
spread-aware null search counts the paths that leave behind the array as zero
gain; this matters only for victims close to the horizon.
(vii) The file size is the optional 0.5\,MB of FTP model~1, scaled to 200\,MHz,
and we study one arrival rate.
(viii) We use ten drops, because each dynamic run is long; all gains are paired per
drop and given with their 95\,\% intervals.
(ix) There are no measurements yet, and the switching time of a real liquid-metal
setup has not been measured; our results show only that any value up to about
0.1\,s is harmless for tracking, and that with set-and-hold the switching time does
not matter. Measurements of the array are future work.

\emph{Future work.} With angular spread, the phase shifters keep a small advantage
in the dynamic tail. It comes from the codebook: detuning couples phase and
amplitude, and a larger phase shift costs amplitude. An independent phase control
based on liquid metal, a topic that is already studied for phase shifters
\cite{gharsalli2026phaseshifter}, would remove this coupling and could close the
gap.
\section{Conclusion}
\label{sec:conclusion}

We placed a real $4\times4$ liquid-metal frequency-agile array, described by its
full-wave CST fields with coupling, losses and mismatch, inside a 3GPP
system-level simulation of FR3 small cells. The same liquid selects the channel
of each AP and, by detuning some elements, places a null towards the foreign user
it disturbs most. Without phase shifters, switches or bias, the LM nulls raise the 5\,\% SINR by 2.8 and 2.4\,dB with 4 and 2 channels
(2.2 and 1.9\,dB with shallower nulls), and they do as well as a 5-bit
phase-shifter array; with angular spread they stay within 0.3\,dB of it, also with
a much larger search. This gain comes from the direction of the nulls, not
from lower power. In a channel with angular spread, a null designed on the
statistics of the spread keeps about 80\,\% of the gain, and a CST check of 24
states chosen by the network confirms the model there within 0.5\,dB. The dynamic study answers
the question of speed: a plan that is set once and held is almost as good as ideal
instant tracking, which adds only 2--3\,\%, and with a real switching time tracking
helps only below about 0.1\,s. For the hotspot deployment, traffic and stationary users studied,
slow, deployment-time reconfiguration is therefore sufficient, and liquid metal
offers it with no power to hold its state. Measurements of the array and an independent
liquid-metal phase control are the next steps.

\bibliographystyle{IEEEtran}
\bibliography{refs}

\begin{thebibliography}{10}
\providecommand{\url}[1]{#1}
\csname url@samestyle\endcsname
\providecommand{\newblock}{\relax}
\providecommand{\bibinfo}[2]{#2}
\providecommand{\BIBentrySTDinterwordspacing}{\spaceskip=0pt\relax}
\providecommand{\BIBentryALTinterwordstretchfactor}{4}
\providecommand{\BIBentryALTinterwordspacing}{\spaceskip=\fontdimen2\font plus
\BIBentryALTinterwordstretchfactor\fontdimen3\font minus
  \fontdimen4\font\relax}
\providecommand{\BIBforeignlanguage}[2]{{%
\expandafter\ifx\csname l@#1\endcsname\relax
\typeout{** WARNING: IEEEtran.bst: No hyphenation pattern has been}%
\typeout{** loaded for the language `#1'. Using the pattern for}%
\typeout{** the default language instead.}%
\else
\language=\csname l@#1\endcsname
\fi
#2}}
\providecommand{\BIBdecl}{\relax}
\BIBdecl

\bibitem{kang2024uppermid}
S.~Kang, M.~Mezzavilla, S.~Rangan, A.~Madanayake, S.~B. Venkatakrishnan,
  G.~Hellbourg, M.~Ghosh, H.~Rahmani, and A.~Dhananjay, ``Cellular wireless
  networks in the upper mid-band,'' \emph{IEEE Open J. Commun. Soc.}, vol.~5,
  pp. 2058--2075, 2024.

\bibitem{3gpp36842}
{3GPP}, ``Study on small cell enhancements for {E-UTRA} and {E-UTRAN}; higher
  layer aspects,'' 3rd Generation Partnership Project (3GPP), Technical Report
  TR 36.842, V12.0.0, 2013.

\bibitem{dai2025graphsurvey}
Y.~Dai, L.~Lyu, N.~Cheng, M.~Sheng, J.~Liu, X.~Wang, S.~Cui, L.~Cai, and X.~S.
  Shen, ``A survey of graph-based resource management in wireless
  networks---{Part I}: Optimization approaches,'' \emph{IEEE Trans. Cogn.
  Commun. Netw.}, vol.~11, no.~4, pp. 2078--2100, 2025.

\bibitem{gharsalli2026phaseshifter}
S.~Gharsalli, R.~Aloui, S.~Mhatli, A.~Corona-Chavez, Z.~Brito-Brito, S.~K.
  Mishra, and I.~Llamas-Garro, ``Comprehensive phase shifter review: State of
  the art and future trends,'' \emph{Prog. Electromagn. Res. B}, vol. 116, pp.
  33--47, 2026.

\bibitem{ramahatla2022review}
K.~Ramahatla, M.~Mosalaosi, A.~Yahya, and B.~Basutli, ``Multiband
  reconfigurable antennas for {5G} wireless and {CubeSat} applications: A
  review,'' \emph{IEEE Access}, vol.~10, pp. 40\,910--40\,931, 2022.

\bibitem{gough2014electrowetting}
R.~C. Gough, A.~M. Morishita, J.~H. Dang, W.~Hu, W.~A. Shiroma, and A.~T. Ohta,
  ``Continuous electrowetting of non-toxic liquid metal for {RF}
  applications,'' \emph{IEEE Access}, vol.~2, pp. 874--882, 2014.

\bibitem{paracha2020lm}
K.~N. Paracha, A.~D. Butt, A.~S. Alghamdi, S.~A. Babale, and P.~J. Soh,
  ``Liquid metal antennas: Materials, fabrication and applications,''
  \emph{Sensors}, vol.~20, no.~1, p. 177, 2020.

\bibitem{wong2021fas}
K.-K. Wong, A.~Shojaeifard, K.-F. Tong, and Y.~Zhang, ``Fluid antenna
  systems,'' \emph{IEEE Trans. Wireless Commun.}, vol.~20, no.~3, pp.
  1950--1962, 2021.

\bibitem{hong2026fassurvey}
H.~Hong, K.-K. Wong, H.~Xu, X.~Guo, F.~Rostami~Ghadi, Y.~Chen, Y.~Xu, C.-B.
  Chae, B.~Liu, K.-F. Tong, and Y.~Zhang, ``A contemporary survey on fluid
  antenna systems: Fundamentals and networking perspectives,'' \emph{IEEE
  Trans. Netw. Sci. Eng.}, vol.~13, pp. 2305--2328, 2026.

\bibitem{lavdas2025egain}
S.~Lavdas, K.~Zafeiropoulos, A.~Ktenas, and C.~Papadias, ``{EGaIn}-based liquid
  antennas: Beam steering and frequency reconfiguration using microfluidic
  control,'' in \emph{Proc. IEEE Computer Society Annual Symposium on VLSI
  (ISVLSI)}, Kalamata, Greece, 2025.

\bibitem{dey2016microfluidic}
A.~Dey, R.~Guldiken, and G.~Mumcu, ``Microfluidically reconfigured wideband
  frequency-tunable liquid-metal monopole antenna,'' \emph{IEEE Trans. Antennas
  Propag.}, vol.~64, no.~6, pp. 2572--2576, 2016.

\bibitem{morishita2013lm}
A.~M. Morishita, C.~K.~Y. Kitamura, A.~T. Ohta, and W.~A. Shiroma, ``A
  liquid-metal monopole array with tunable frequency, gain, and beam
  steering,'' \emph{IEEE Antennas Wireless Propag. Lett.}, vol.~12, pp.
  1388--1391, 2013.

\bibitem{ji2025lowrcs}
L.-Y. Ji, Y.~Han, and X.~Hong, ``Low-{RCS} frequency-reconfigurable
  {Fabry--Perot} antenna based on liquid metal metasurface,'' \emph{IEEE
  Antennas Wireless Propag. Lett.}, vol.~24, no.~11, pp. 4417--4421, 2025.

\bibitem{hossain2017parasitic}
M.~A. Hossain, I.~Bahceci, and B.~A. Cetiner, ``Parasitic layer-based radiation
  pattern reconfigurable antenna for {5G} communications,'' \emph{IEEE Trans.
  Antennas Propag.}, vol.~65, no.~12, pp. 6444--6452, 2017.

\bibitem{deshpande2025icc}
N.~V. Deshpande, J.~Carlson, M.~R. Castellanos, and R.~W. Heath, Jr.,
  ``Frequency-selective beamforming and single-shot beam training with dynamic
  metasurface antennas,'' in \emph{Proc. IEEE Int. Conf. Commun. (ICC)}, 2025.

\bibitem{deshpande2025milcom}
N.~V. Deshpande, I.~Kilinc, J.~Carlson, and R.~W. Heath, Jr.,
  ``Frequency-reconfigurable adhoc networks with dynamic metasurface
  antennas,'' in \emph{Proc. IEEE Military Commun. Conf. (MILCOM)}, 2025, pp.
  460--465.

\bibitem{3gpp38901}
{3GPP}, ``Study on channel model for frequencies from 0.5 to 100 {GHz},'' 3rd
  Generation Partnership Project (3GPP), Technical Report TR 38.901, V19.2.0,
  2025.

\bibitem{liu2026raa}
M.~Liu, M.~Li, R.~Liu, and A.~L. Swindlehurst, ``Reconfigurable antenna arrays:
  Bridging electromagnetics and signal processing,'' \emph{IEEE Commun. Mag.},
  vol.~64, no.~12, pp. 224--230, 2026.

\bibitem{nikolaou2006pin}
S.~Nikolaou, R.~Bairavasubramanian, C.~Lugo, Jr., I.~Carrasquillo, D.~C.
  Thompson, G.~E. Ponchak, J.~Papapolymerou, and M.~M. Tentzeris, ``Pattern and
  frequency reconfigurable annular slot antenna using {PIN} diodes,''
  \emph{IEEE Trans. Antennas Propag.}, vol.~54, no.~2, pp. 439--448, 2006.

\bibitem{suryapaga2024review}
V.~Suryapaga and V.~V. Khairnar, ``Review on multifunctional pattern and
  polarization reconfigurable antennas,'' \emph{IEEE Access}, vol.~12, pp.
  90\,218--90\,251, 2024.

\bibitem{iannacci2020rfmems}
J.~Iannacci, G.~Resta, A.~Bagolini, F.~Giacomozzi, E.~Bochkova, E.~Savin,
  R.~Kirtaev, A.~Tsarkov, and M.~Donelli, ``{RF-MEMS} monolithic {K} and {Ka}
  band multi-state phase shifters as building blocks for {5G} and {Internet of
  Things (IoT)} applications,'' \emph{Sensors}, vol.~20, no.~9, p. 2612, 2020.

\bibitem{ghassemiparvin2020payoffs}
B.~Ghassemiparvin and N.~Ghalichechian, ``Reconfigurable antennas: quantifying
  payoffs for pattern, frequency, and polarisation reconfiguration,'' \emph{IET
  Microw. Antennas Propag.}, vol.~14, no.~3, pp. 149--153, 2020.

\bibitem{sadiq2024singlemotor}
A.~M. Sadiq, M.~Liu, X.~Zhang, Y.~Luo, Y.~Chen, and K.~Ma, ``Single-motor
  controlled mechanically frequency reconfigurable unidirectional antenna array
  with stable radiation patterns,'' \emph{IEEE Open J. Antennas Propag.},
  vol.~5, no.~6, pp. 1773--1785, 2024.

\bibitem{mitha2023null}
T.~Mitha and M.~Pour, ``Null steering in linear array antennas with
  electronically displaced phase center dual-mode antenna elements,''
  \emph{IEEE Trans. Antennas Propag.}, vol.~71, no.~3, pp. 2843--2848, 2023.

\bibitem{salmi2025reactive}
A.~Salmi, M.~Capek, L.~Jelinek, A.~Lehtovuori, and V.~Viikari, ``Optimization
  of embedded element patterns of reactively loaded antenna arrays,''
  \emph{IEEE Trans. Antennas Propag.}, vol.~73, no.~10, pp. 7655--7669, 2025.

\bibitem{altinoklu2026lorentzian}
A.~Altinoklu and L.~Musavian, ``Lorentzian-constrained holographic beamforming
  optimization in multi-user networks with dynamic metasurface antennas,''
  \emph{IEEE Trans. Wireless Commun.}, vol.~25, pp. 10\,225--10\,240, 2026.

\bibitem{monderer1996potential}
D.~Monderer and L.~S. Shapley, ``Potential games,'' \emph{Games and Economic
  Behavior}, vol.~14, no.~1, pp. 124--143, 1996.

\bibitem{cst2019}
{Dassault Syst\`{e}mes}, ``{CST Studio Suite} 2019,'' Dassault Syst\`{e}mes
  Simulia, 2019.

\bibitem{3gpp38104}
{3GPP}, ``{NR}; base station ({BS}) radio transmission and reception,'' 3rd
  Generation Partnership Project (3GPP), Technical Specification TS 38.104,
  V19.6.0, 2026.

\end{thebibliography}

\begin{IEEEbiography}[{\includegraphics[width=1in,height=1.25in,clip,keepaspectratio]{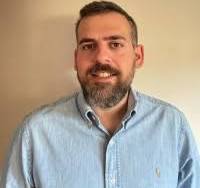}}]{SPYROS LAVDAS (MEMBER, IEEE)}
received the degree in electrical and computer engineering from the Democritus University of Thrace, Greece, and the Ph.D. degree in electronic and electrical engineering from University College London (UCL), U.K. He is an Assistant Professor with the Department of Computing and Mathematics, Deree -- The American College of Greece (ACG), Athens, Greece, and a member of the SWiFT Lab of the ACG Research Center. He works on the EU SNS JU project MULTIPLY-6G. His research interests include wireless communications, liquid antennas, reconfigurable antennas and intelligent surfaces, beamforming and MIMO, 5G/6G and mmWave systems, RF and microwave design, computational electromagnetics, the Internet of Things and LoRaWAN, and physical layer security, with machine learning as a common tool.
\end{IEEEbiography}

\begin{IEEEbiography}[{\includegraphics[width=1in,height=1.25in,clip,keepaspectratio]{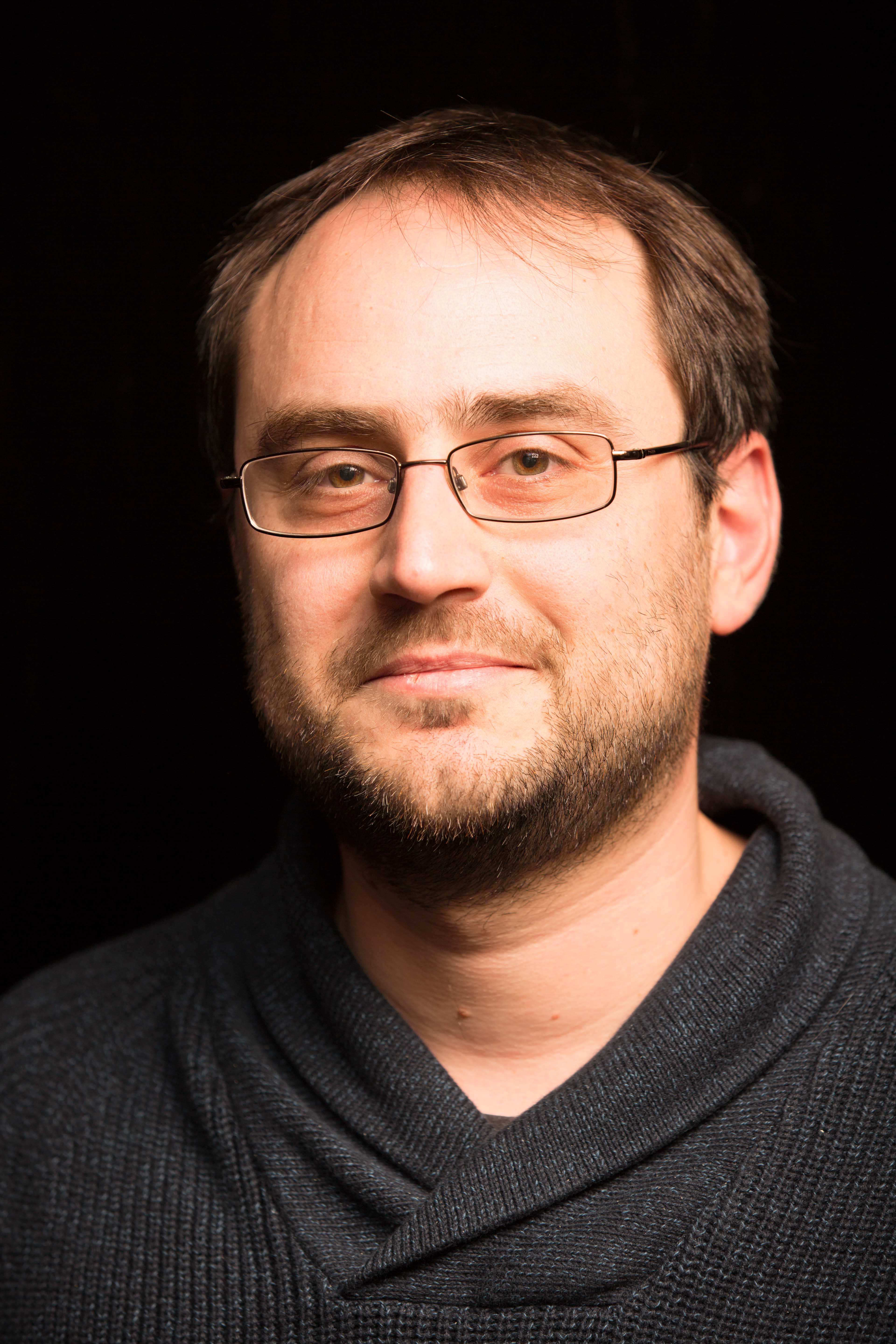}}]{GEORGE A. ROPOKIS}
received the Diploma degree in computer engineering and informatics from the University of Patras, Greece, in 2004, the M.Sc. degree in mobile and satellite communications from the University of Surrey, U.K., and the Ph.D. degree in wireless communications from the University of Patras, in 2010. From 2012 to 2014, he was a Visiting Scientist with the Mobile Communications Department, EURECOM, France. From 2016 to 2018, he was a Research Fellow with the CONNECT Centre, Trinity College Dublin, Ireland. From 2018 to 2022, he was an Associate Professor with CentraleSup\'elec, Campus Rennes, France. He is currently an Associate Professor with the Department of Computing and Mathematics, The American College of Greece, Athens, Greece. His research interests include the performance analysis and optimization of wireless communication systems.
\end{IEEEbiography}

\begin{IEEEbiography}[{\includegraphics[width=1in,height=1.25in,clip,keepaspectratio]{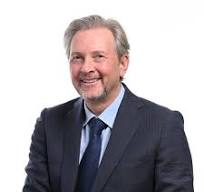}}]{CONSTANTINOS B. PAPADIAS (Fellow, IEEE)}
is the Associate Vice President for Research and Innovation of The American College of Greece (ACG), where he is also the Executive Director of the Research, Technology and Innovation Network (RTIN), Head of the Smart Wireless Future Technologies (SWiFT) Lab, and Professor of Information Technology. He recently served as interim Dean of Deree College's School of Science and Technology and, before that, was the Dean of Athens Information Technology (AIT). He was an Adjunct Professor with Columbia University, Carnegie Mellon University, Aalborg University, and the University of Cyprus. He has been active in signal processing, machine learning, wireless systems and networks, and biomedical engineering for over 30 years, with over 260 papers, 12 patents, 4 books, more than 11\,800 citations (h-index 52), and 4 best paper awards. He has participated in several EU-funded projects, including the ongoing SNS-6G project MULTIPLY-6G and the MSCA Doctoral Network ISLANDS, where he is Scientific Manager. He is a Fellow of IEEE, the European Alliance of Innovation, and the International Artificial Intelligence Industry Alliance. He was a member of Greece's sectorial scientific council of Engineering Sciences (2020--2022) and recently served as the IEEE Signal Processing Society's Director-at-Large for Region 8.
\end{IEEEbiography}

\makeatletter
\def\EOD{\global\eoddefinedtrue}
\makeatother
\EOD

\end{document}